\documentclass{article}

\usepackage[english]{babel}

\usepackage[letterpaper,top=2cm,bottom=2cm,left=3cm,right=3cm,marginparwidth=1.75cm]{geometry}

\usepackage{graphicx}
\usepackage{jheppub}
\usepackage{xcolor}
\usepackage{amsfonts}
\usepackage{latexsym}
\usepackage{amsmath,amssymb}
\usepackage{verbatim}
\usepackage{comment}
\usepackage{hyperref}
\usepackage{circuitikz}
\usepackage[normalem]{ulem}
\numberwithin{equation}{section}
 
\def\be{\begin{equation}}
\def\ee{\end{equation}}
\def \ba {\begin{aligned}}
\def \ea {\end{aligned}}
\def \bea{\begin{eqnarray}}
\def \eea{\end{eqnarray}}

\def \g {\gamma}

\def \l {\lambda}

\def \lam {\lambda}

\def \p {\partial}

\newcommand{\mt}[1]{\textrm{\tiny #1}}

\newcommand{\SO}{\mathrm{SO}}

\title{Flipped modular flow and AdS$_3$ swing surfaces}
\author[a]{Joan Sim\'on,}
\author[a,b]{Boyang Yu}
\affiliation[a]{School of Mathematics and Maxwell Institute for Mathematical Sciences, University of Edinburgh, Edinburgh EH9 3FD, UK}
\affiliation[b]{Center for High Energy Physics, Peking University, No.5 Yiheyuan Rd, Beijing 100871, P.R. China}
\emailAdd{j.simon@ed.ac.uk, v1byu33@ed.ac.uk}
\date{}
\compress

\abstract{The swing surface prescription \cite{Apolo:2020bld} reproduces the entanglement entropy of 2d Carrollian CFTs in highest-weight representations in three dimensional flat holography. Swing surfaces in AdS$_3$ are bulk extremal surfaces associated with boundary flows where the right chiral contribution flips sign. Building on the known modular momentum construction, we compute the regulated bench lengths selected by families of null ropes in global and Poincar\'e AdS$_3$ and on the covering space
of rotating BTZ, and examine their flat limits. In the rotating BTZ case, the bench can extend behind the outer horizon, thus probing deeper bulk physics than the RT surface. These bench lengths capture the 2pt functions of primary operators with equal left and right zero-mode labels in the flipped vacuum Virasoro representation. In a free
Majorana fermion model, reversing the right-moving polarization reverses the right-moving part of the interval modular flow while leaving its entropy unchanged. The geometric calculation and the fermion model provide complementary
evidence for a conjectured chiral sign rule for interval entropy in the flipped representation. We also discuss the analytic continuation of AdS$_3$ swing surfaces to timelike boundary intervals and its relation to CFT timelike entanglement entropy.
}

\begin{document}

\maketitle

\section{Introduction}
\label{sec:intro}

Understanding how quantum information is encoded geometrically beyond AdS/CFT is an important task. Recent 3d flat holography developments pointed out the importance of \textit{swing surfaces} \cite{Apolo:2020bld}. In this work, our goal is to identify the AdS$_3$ origin of such surfaces, their 2d CFT microscopic interpretation and their ability to probe deeper bulk physics than other extremal surfaces. 

In a holographic CFT, the Ryu--Takayanagi prescription and its covariant Hubeny--Rangamani--Takayanagi extension identify the entanglement entropy of a spatial boundary region $\mathcal{A}$ with the area of a bulk extremal surface anchored to $\p\mathcal{A}$ \cite{Ryu:2006bv,Ryu:2006ef,Hubeny:2007xt}; see \cite{Nishioka:2009un} for a review.  In AdS$_3$/CFT$_2$, this surface is a geodesic, and for a single boundary interval the answer reproduces the universal CFT$_2$ result \cite{Holzhey:1994we,Calabrese:2004eu}. The replica derivation of Lewkowycz and Maldacena \cite{Lewkowycz:2013nqa}, closely related to the Rindler construction of \cite{Casini:2011kv}, gives a useful geometric interpretation of this geodesic: it is the fixed locus of the bulk modular flow.

In 3d flat holography, the asymptotic symmetry algebra at null infinity is BMS$_3$ \cite{Barnich:2006av}, an ultra-relativistic contraction of two Virasoro algebras. The putative dual theory has been dubbed, in modern field-theory language, as a 2d Conformal Carrollian field theory (CCFT$_2$) \cite{Bagchi:2009pe,Bagchi:2010zz,Bagchi:2012cy,Duval:2014uva}. Entanglement entropy in these theories has been studied using various methods \cite{Bagchi:2014iea,Jiang:2017ecm, Merbis:2019wgk,Hijano:2017eii, Fareghbal:2020dtq}.  For pure Einstein gravity, the universal single-interval answer is controlled by the BMS$_3$ central charge $c_M=\frac{3}{G_{\mt{N}}}$ and is linear in the ratio of the temporal and spatial sizes of the interval. 

The bulk dual of this CCFT entropy is \textit{not} an RT geodesic ending at the entangling points at null infinity. Instead, the flat-space modular flow has a bulk bifurcation surface that is generally not anchored at the boundary interval.  The proposed homologous object is a composite curve: null geodesics, called ropes, are shot inward from the endpoints of the boundary interval and select a finite spacelike segment, called the bench, on the bifurcation surface.  The union of the two ropes and the bench is the \textit{swing surface} \cite{Wen:2018mev, Apolo:2020bld,Apolo:2020qjm}.  Since the ropes are null, the gravitational area is entirely from the bench.  This construction provides a sharp departure between flat and AdS holography.

The universal two-point function and entanglement entropy matched by the swing-surface proposal are derived using highest-weight CCFT Ward identities and the corresponding replica construction \cite{Bagchi:2009pe,Bagchi:2014iea}. This is confusing since standard AdS$_3$/CFT$_2$ computations are organized by highest-weight representations of the two Virasoro algebras. Their flat limit contraction  gives rise to \textit{induced} CCFT$_2$ representations, as expected from the Poincar\'e-like structure of the BMS$_3$ group and its co-adjoint orbits \cite{Barnich:2014kra,Barnich:2015uva}. This known tension was recently emphasized in \cite{Aggarwal:2025hji}, where it was shown that highest-weight BMS$_3$ characters arise as the flat limit contraction of flipped CFT$_2$ characters, those obtained by combining standard highest-weight representations for the left movers and lowest-weight representations for the right movers. The lifts of other highest-weight CCFT$_2$ observables to
flipped CFT$_2$ representations have also been studied for
stress tensor correlators \cite{Yu:2026onm} and light non-vacuum
BMS$_3$ blocks \cite{Yu:2026fsv}. These results suggest the AdS$_3$ origin of the swing surface must be encoded on, what we may dub, a \textit{flipped sector} of the 2d CFT, one involving a different vacuum state defined by a different (flipped) representation of the two Virasoro algebras. 

A further hint supporting this suggestion comes from geometric modular flows. Both the boundary modular flow giving rise to the RT surface in AdS$_3$ and the one giving rise to the flat swing surface have a bulk geometric action. If the second has an AdS$_3$ origin and both the standard CFT$_2$ vacuum and the flipped vacuum share the same classical dual geometry, one would expect the existence of \textit{different} vector fields preserving the same boundary causal diamond and leading to different bulk bifurcation surfaces. This is precisely what one finds for ordinary modular flow and modular momentum in \cite{Czech:2017zfq,Das:2019iit}  and the bulk constructions of \cite{Fareghbal:2020dtq,Wen:2024yny}. 

The goal of this work is to identify the AdS$_3$/CFT$_2$ origin of the highest-weight Flat$_3$/CCFT$_2$ swing surface.  To do so, we consider the causal diamond of a single boundary interval. We find two conformal Killing vectors preserving this causal diamond. The first one leads to the standard modular flow and its bulk extension reproduces the RT surface as its bifurcation surface. The second one differs by a sign in the right-moving sector. It has the same imaginary period as the first and its bulk extension defines an AdS$_3$ swing surface with a finite flat limit matching the known flat swing surface. The two constructions also differ in the bulk regions they probe. In rotating BTZ, for instance, the bench can extend behind the outer horizon, unlike the RT surface associated with the same boundary interval.

We reproduce the length of the bulk bench using the 2pt function of a specific spinning operator computed in the flipped vacuum, which is defined by a highest-weight representation for the left movers but a lowest-weight one for the right movers. This gives a microscopic  interpretation of the geometric results above. Our findings suggest
the flipped modular Hamiltonian should be identified as one whose anti-holomorphic piece flips sign with respect to the standard modular flow, as suggested by our classical vector field flows. We provide an explicit check for this expectation by considering a 2d free fermion CFT, where calculations can be performed analytically.

Our geometric flow analysis can be equally applied to single boundary timelike intervals. This allows us to compare with recent discussions in the literature regarding timelike entanglement entropy (see \cite{Doi:2023zaf,Heller:2024whi} among many more references on the subject). After reproducing such claims, we study the analytic continuation of our AdS spacelike swing surfaces. At fixed cut-off rope parameters, the analytically continued
bench length acquires an imaginary part that can be reproduced with a complex geodesic for a canonical choice of null ropes.

The organization of this work is as follows.  Section \ref{sec:review} reviews the CCFT replica computation and the flat-space swing surface. Section \ref{sec:AdS-swing} reviews the construction of the AdS swing surface in global and Poincar\'e AdS$_3$, including the existence of some light-sheaf ambiguity, and extends it to the rotating BTZ black hole.  Section \ref{sec:microscopic} gives a microscopic interpretation of the bulk bench length in terms of quantum correlations in the flipped vacuum. The point about AdS swing surfaces probing bulk physics deeper than RT surfaces is further stressed in section~\ref{sec:inner-horizon}. Section~\ref{sec:fermion} confirms the behavior of the flipped modular Hamiltonian with an exact calculation within a 2d chiral fermion theory. Section~\ref{sec:timelike} studies the analytic continuation of the AdS swing surface and connects it to recent timelike entanglement discussions. We finish with a summary of results and comment on open problems in section~\ref{sec:conclusion}.

\textit{Note added.} The AdS origin of flat swing surfaces has also recently been investigated in \cite{Caminiti:2026pma}, where a complementary interpretation was proposed in terms of mutual information. However, when stressing the ability of AdS swing surfaces to probe bulk physics deeper than the RT surface, section~\ref{sec:inner-horizon} overlaps with their arguments.

\section{Review of entanglement entropy in Flat$_3$/CCFT$_2$}
\label{sec:review}

Since some of the methods used later on are non-standard within AdS/CFT, we briefly review their application to the computation of entanglement entropy within 3d flat holography and 2d conformal Carrollian field theories. For a given boundary interval at null infinity, the associated entanglement entropy can be computed using either the replica trick \cite{Bagchi:2014iea} or the Rindler method \cite{Jiang:2017ecm}. Here, we review the replica method and its bulk extension, the swing surface proposal originally formulated in \cite{Apolo:2020bld}. 

Putative holographic theories dual to 3d gravity with vanishing cosmological constant are believed to be BMS$_3$ invariant. In modern terminology, they are expected to be 2d conformal Carrollian theories. BMS$_3$ appears as the asymptotic symmetry algebra of three-dimensional asymptotically
flat spacetimes at null infinity \cite{Ashtekar:1996cd}
\be\ba
 [\mathcal{L}_n,\mathcal{L}_m]&=(n-m)\mathcal{L}_{n+m}+\frac{c_\mt{L}}{12}(n^3-n)\delta_{n+m,0}\,,\\
 [\mathcal{L}_n,\mathcal{M}_m]&=(n-m)\mathcal M_{n+m}+\frac{c_\mt{M}}{12}(n^3-n)\delta_{n+m,0}\,,\\
 [\mathcal{M}_n,\mathcal{M}_m]&=0\,.
 \ea\ee
The latter can emerge as the Wigner-In\"{o}n\"{u} contraction \cite{Barnich:2006av}
 \be
\mathcal{L}_n=L_n-\bar L_{-n},\quad \mathcal{M}_n=\varepsilon(L_n+\bar L_{-n})\,, \qquad \varepsilon \to 0
\ee
 of the 2d CFT algebra
 \begin{equation}
\begin{aligned}
  \left[L_m,\,L_n\right] &= (m-n)\,L_{m+n} + \frac{c}{12}m\,(m^2-1)\,\delta_{m+n,0}\,, \\
  \left[\bar L_m,\,\bar L_n\right] &= (m-n)\,\bar L_{m+n} + \frac{\bar c}{12}m\,(m^2-1)\,\delta_{m+n,0}\,,
\end{aligned}
\label{eq:CFT-algebra}
\end{equation}
with $c_\mt{L} = c-\bar c$ and $c_\mt{M} = \varepsilon\,(c + \bar{c})$. For holographic theories, asymptotically AdS$_3$ spacetimes satisfying Brown-Henneaux boundary conditions \cite{Brown:1986nw} have $c=\bar c = \frac{3\ell}{2G_\mt{N}}$. Taking $\varepsilon=\frac{1}{\ell}$ leads to 
\be\label{bms-dict}
c_\mt{L}=0\,, \qquad c_\mt{M} = \frac{3}{G_{\mt{N}}}\,.
\ee

\subsection{Replica trick}

Consider a CCFT$_2$ on the plane with coordinates $(u,x)$ and symmetry generators given by
\be\label{bms-bdy}
\mathcal{L}_n=-x^{n+1}\p_x-(n+1)x^nu\p_u\,,\quad \mathcal{M}_n=-x^{n+1}\p_u\,,
\ee
In the highest-weight representation, a state is labeled by the eigenvalues of $\mathcal{L}_0$ and $\mathcal{M}_0$
\be
\mathcal{L}_0|\Delta,\xi\rangle=\Delta|\Delta,\xi\rangle\,,\quad \mathcal{M}_0|\Delta,\xi\rangle=\xi|\Delta,\xi\rangle\,.
\ee
Defining a primary operator $O_i$ with weights $\Delta_i,\xi_i$ in an analogous way to a 2d CFT, their vacuum 2pt function takes the form \cite{Bagchi:2009ca,Bagchi:2009pe}
\be\label{bms:2pt}
\langle O_1(x_1,u_1)O_2(x_2,u_2)\rangle\propto x_{12}^{-2\Delta_1}e^{-2\xi_1\frac{u_{12}}{x_{12}}}\delta_{\Delta_1\Delta_2}\delta_{\xi_1\xi_2}\,,
\ee
where $u_{12}=u_1 - u_2$ and $x_{12}=x_1- x_2$.

Consider a single symmetric interval $\mathcal{A}$
\be\label{int1}
\mathcal{A}:\left(-\frac{\ell_u}{2},-\frac{\ell_x}{2}\right)\to \left(\frac{\ell_u}{2},\frac{\ell_x}{2}\right)\,.
\ee
To compute the entanglement entropy $S_{\mathcal{A}}$
\be
S_{\mathcal{A}}=-\text{Tr}\rho_{\mathcal{A}}\ln\rho_{\mathcal{A}}\,,
\ee
use the replica trick to determine the R\'enyi entropy $S^{(n)}_{\mathcal{A}}=\frac{1}{1-n}\ln\text{Tr}\rho^n_{\mathcal{A}}$ and extract $S_{\mathcal{A}}$ through the limit
\be
S_{\mathcal{A}}=\lim_{n\to1}S^{(n)}_{\mathcal{A}}\,.
\ee
To compute the R\'enyi entropy, one glues $n$ copies of the system along the interval in a cyclic way and gets a $n$-sheeted Riemann surface with the partition function $Z_n(\mathcal{A})$. It follows
\be
\text{Tr}\rho^n_{\mathcal{A}}=\frac{Z_n(\mathcal{A})}{Z_1(\mathcal{A})^n}\quad \Rightarrow\quad S_{\mathcal{A}}=-\lim_{n\to1}\frac{\p}{\p n}\frac{Z_n(\mathcal{A})}{Z_1(\mathcal{A})^n}\,.
\ee
    By studying the expectation values of stress tensors on the $n$-sheeted Riemann surface, it is shown that $\text{Tr}\rho^n_{\mathcal{A}}$ transforms in the same way as the $n$th power of the correlator of two primary twist operators $\sigma_n$ inserted at the endpoints of $\mathcal{A}$ with weights \cite{Bagchi:2014iea}
\be
\Delta_n=\frac{c_\mt{L}}{24}\left(1-\frac{1}{n^2}\right)\,,\quad \xi_n=\frac{c_\mt{M}}{24}\left(1-\frac{1}{n^2}\right)\,.
\ee
Using \eqref{bms:2pt} and focusing on the CCFT$_2$ dual to 3d pure Einstein gravity satisfying \eqref{bms-dict}, we find
\be
\ln\text{Tr}\rho^n_{\mathcal A}=-\frac{c_\mt{M}}{12}\left(n-\frac{1}{n}\right)\frac{\ell_u}{\ell_x}\,.
\ee
This leads to the entanglement entropy \cite{Bagchi:2014iea}
\be\label{bms-ee}
S_{\mathcal{A}}=\frac{c_\mt{M}}{6}\frac{\ell_u}{\ell_x}\,.
\ee

\subsection{Swing surface proposal}
\label{sec:swing}

Lewkowycz and Maldacena \cite{Lewkowycz:2013nqa} showed the $n$-sheeted Riemann surface can be extended to a bulk replica manifold $\mathcal{N}_n$ featuring a $Z_n$ symmetry. Then $\ln\text{Tr}\rho^n_{\mathcal{A}}$ equals the on-shell action of the quotient manifold $\hat{\mathcal{N}}_n=\mathcal{N}_n/Z_n$
\be
\ln\text{Tr}\rho^n_{\mathcal{A}}=-n(I[\hat{\mathcal{N}}_n]-I[\mathcal N_1])\,.
\ee
The fixed points of the $Z_n$ symmetry form a codimension two surface in $\mathcal{N}_n$ and a conical defect in $\hat{\mathcal{N}}_n$. For pure Einstein gravity, $\p_n I[\hat{\mathcal N}_n\big|_{n=1}$ equals the area of the fixed-point surface divided by $4G_{\mt N}$. Within AdS$_{d+1}$/CFT$_d$, this proves the RT proposal. In particular, when $d=2$, the RT surface is a geodesic homologous to the boundary interval $\mathcal{A}$. 

In 3d flat holography, reference \cite{Apolo:2020bld}\footnote{See also \cite{Wen:2018mev} for the application of the generalised Rindler method to warped CFTs and BMS invariant theories.} pioneered the use of the generalised Rindler method to reproduce \eqref{bms-ee}. This work argued for the existence of a bulk curve $(\gamma)$ as the fixed points of the replica symmetry. However, this curve does not touch the boundary and is usually infinitely extended. To satisfy the homology condition, the authors in \cite{Apolo:2020bld} shoot null geodesics $(\gamma_{(p)})$, called \textit{ropes}, that are tangent to the bulk modular flow from each endpoint of $\mathcal{A}$, i.e. $p\in\p\cal A$. The ropes intersect the bulk surface $\gamma$ determining a finite segment of the bulk curve $(\hat\gamma)$, called the bench. The union of the bench and the two ropes defines a curve that is homologous to the boundary interval. This construction leads to the \textit{swing surface} proposal
\be
S_\mathcal{A}=  \min  \underset {X_{\cal A}\sim \cal A }{\textrm{ext}}  \frac{\textrm{Area}(X_{\cal A} )}{4 G_{\mt N}},\qquad X_{\cal A} =\hat\gamma \cup_{p\in\p\cal A}\gamma_{(p)},
\label{eq:Rindler-prop}
\ee
where $X_{\cal A}$ is the composite curve just described. 

The computation of the bench and the ropes follows from the bulk modular flow generator $\xi^{\text{flat}}$\footnote{All modular flows discussed here allow for a geometric action. In the bulk, such flows are generated by vector fields. When mapping to the field theory description, it is understood these are replaced by the corresponding conserved charges.}.
This is an isometry generator obtained as the unique bulk extension of the boundary modular flow generator $\zeta^{\text{flat}}$. The latter must be a linear combination of vacuum symmetry generators, i.e. $\mathcal{L}_n,\,\mathcal{M}_n$ for $n=0,\pm1$ with fixed points being the endpoints $\p\mathcal{A}$. For the interval \eqref{int1}, this fixes $\zeta^{\text{flat}}$ to be
\be
\zeta^{\text{flat}}=\sum_{i=-1}^1(a_i\,\mathcal{L}_i+b_i\,\mathcal{M}_i)\,,
\ee
with
\be
(a_1,a_0,a_{-1})=a_1\left(1,0,-\frac{\ell_x^2}{4}\right)\,,\quad (b_1,b_0,b_{-1})=b_1\left(1,0,-\frac{\ell_x^2}{4}\right)+a_1\left(0,0,-\frac{\ell_u \ell_x}{2}\right)\,.
\ee
The remaining coefficients $a_1,b_1$ can be determined by requiring that the flow $e^{s\zeta^{\text{flat}}}$ has imaginary periodicity $i$. This leads to $a_1=\frac{2\pi}{\ell_x}$ and $b_1=-\frac{2\pi \ell_u}{\ell_x^2}$.

Consider the Poincar\'e vacuum, dual to the vacuum state of the CCFT on the plane, with metric
\be
ds^2=-2dudr+r^2dx^2\,.
\ee
Each vector field $\mathcal{L}_n,\,\mathcal{M}_n$ in \eqref{bms-bdy} can be uniquely extended to a bulk vector field $\tilde{\mathcal{L}}_n,\tilde{\mathcal{M}}_n$ generating a BMS$_3$ transformation. Focusing on the global part $n=0,\pm1$, we have \cite{Apolo:2020qjm}
\be\ba
\tilde{\mathcal{L}}_n&=\left(-x^{n+1}+\frac{n(n+1)x^{n-1}u}{r}\right)\p_x-(n+1)x^nu\p_u +(n+1)rx^n \p_r\,,\\
\tilde{\mathcal{M}}_n&=\frac{(n+1)x^n}{r}\p_x-x^{n+1}\p_u-(n+1)nx^{n-1}\p_r\,.
\ea
\ee
The bulk modular flow generator $\xi^{\text{flat}}$ is simply given by
\be\label{modular:flat}
\xi^{\text{flat}}=\sum_{i=-1}^1(a_i\tilde{\mathcal{L}}_i+b_i\tilde{\mathcal{M}}_i)\,.
\ee
The fixed points of $\xi^{\text{flat}}$ determine the surface $\gamma_{\xi^{\text{flat}}}$ \cite{Apolo:2020qjm}
\be
\gamma_{\xi^{\text{flat}}}: u=\frac{\ell_u x}{2\ell_x}-\frac{\ell_x^2r}{8}\,,\quad r=-\frac{\ell_u}{\ell_xx}\,.
\ee
Reference  \cite{Apolo:2020qjm} also gives the ropes\footnote{The null geodesics emanating from the endpoints that are tangent to $\xi^{\text{flat}}$ are not unique but expand a light sheaf. This was first pointed out in \cite{Godet:2019wje} and will be explained in more detail when we discuss swing surfaces in AdS$_3$.}
\be
\gamma_\pm: u=\pm\frac{\ell_u}{2}\,,\quad x=\pm\frac{\ell_x}{2}\,.
\ee
These can be checked to be tangent to ${\xi^{\text{flat}}}$. The intersections $\gamma_{\xi^{\text{flat}}}\cap\gamma_\pm$ determine the bench $\hat\gamma_{\xi^{\text{flat}}}$,
a finite interval along the curve $\gamma_{\xi^{\text{flat}}}$ labelled by $r_\mp = \mp 2\frac{\ell_u}{\ell_x^2}$. The swing surface is $X_{\mathcal{A}}=\hat\gamma_{\xi^{\text{flat}}}\cup\gamma_+\cup\gamma_-$ and its area is given by the length of $\hat\gamma_{\xi^{\text{flat}}}$. Using $\Delta s^2 = -2\Delta u \Delta r + r_- r_+(\Delta x)^2$, this leads to
\be
\frac{\text{Area}(X_{\cal A})}{4G_\mt{N}}=\frac{\ell_u}{2G_\mt{N} \ell_x}\,,
\label{eq:bulk-flat}
\ee
which agrees with \eqref{bms-ee} using \eqref{bms-dict}.

\section{Swing surfaces in AdS$_3$}
\label{sec:AdS-swing}

Consider a boundary causal diamond within  the AdS$_3$/CFT$_2$ correspondence. Any vector field leaving the diamond invariant allows an extension into the bulk. Quantum mechanically, whenever the modular Hamiltonian action is geometric, one can replace the vector field by the corresponding conserved charge operator. This is the situation we shall study here by focusing on causal diamonds of a single interval on the cylinder and the plane, and their bulk causal wedges in global AdS$_3$, Poincar\'e AdS$_3$ and the BTZ black hole.

Following the symmetry-based approach of \cite{Apolo:2020qjm}, we consider global conformal flows preserving the causal diamond of a boundary interval. As detailed in Appendix~\ref{sec:appA}, diamond preservation and the standard chiral normalization leave two relative-sign choices. These correspond to the ordinary modular flow and the modular-momentum flow \cite{Czech:2017zfq,Das:2019iit}. The former gives rise to the RT prescription. We shall refer to the latter as the flipped modular flow and study its bulk extension and its relation to flipped representations.

The second vector field has a different set of bulk fixed points. Applying the Rindler method allows us to compute the length of the bench in the mentioned AdS$_3$ backgrounds. As already known in the literature \cite{Fareghbal:2020dtq}, the flat limit of this second class of vector fields is finite and matches the vector fields preserving the analogous causal diamond at null infinity in flat space. The goal of this section is to compute the bench length within AdS$_3$, including the extension of the ambiguity originally pointed out in 3d flat gravity \cite{Godet:2019wje} to finite AdS$_3$ curvature.

\subsection{Global AdS$_3$}

The metric of global AdS$_3$ is
\be\label{gAds}
ds^2=L^2(-\cosh^2\rho d\tau^2+d\rho^2+\sinh^2\rho\, d\theta^2)\,,\quad \theta\sim\theta+2\pi\,.
\ee
To take the flat limit, it is convenient to perform the coordinate transformation
\be
\sinh\rho=\frac{r}{L}\,,\quad \tau=\frac{u}{L}+\arctan\frac{r}{L}\,.
\ee
This maps \eqref{gAds} to the global Bondi-AdS$_3$ metric
\be\label{gBondi-AdS}
ds^2=-\left(1+\frac{r^2}{L^2}\right)du^2-2dudr+r^2d\theta^2\,.
\ee
The six $\mathfrak{so}(2,2)$ isometry generators are  given by
\be\ba\label{iso}
L_{\pm1}&=\frac{iL}{2}e^{\pm i(\theta+u/L)}\left(\p_u-(1\pm\frac{ir}{L})\p_r+(\frac{1}{L}\mp\frac{i}{r})\p_\theta\right)\,,\quad L_0=\frac{iL}{2}(\p_u+\frac{1}{L}\p_\theta)\,,\\
\bar L_{\pm1}&=\frac{iL}{2}e^{\pm i(\theta-u/L)}\left(\p_u-(1\mp\frac{ir}{L})\p_r-(\frac{1}{L}\pm\frac{i}{r})\p_\theta\right)\,,\quad\bar L_0=-\frac{iL}{2}(\p_u-\frac{1}{L}\p_\theta)\,.
\ea\ee
These close two copies of the $\mathfrak{sl}(2,\mathbb{R})$ algebra
\be
[L_m,L_n]=(m-n)L_{m+n}\,,\quad[\bar L_m,\bar L_n]=(m-n)\bar L_{m+n}\,
\ee
with $m,n=0,\pm1$.
We choose the spacelike boundary interval $\mathcal{A}$ to be
\be\label{interval}
\mathcal{A}:(-u_0,-\theta_0)\to(u_0,\theta_0)
\ee
with $u_0>0,\theta_0>0$ and $L\theta_0 > u_0$. Since the boundary metric of \eqref{gBondi-AdS} is 
$d\theta^2-\frac{du^2}{L^2}$, the upper and lower corners of the causal diamond of $\mathcal{A}$ are given by
\be\label{up-low}
(u=L\theta_0,\ \theta=\frac{u_0}{L})\,,\quad (u=-L\theta_0,\ \theta=-\frac{u_0}{L})\,.
\ee
We denote by $\mathcal{A}^\prime$ the timelike interval with endpoints \eqref{up-low}.

As discussed in appendix \ref{sec:appA}, given the causal diamond associated with the boundary interval $\mathcal{A}$, there exist two boundary modular flows preserving the diamond  \cite{Wen:2024yny}. The corresponding modular vector fields $\zeta_\pm$ have a unique bulk extension
\be
\xi_\pm = \sum_{i=-1}^1a_iL_i\pm \bar a_i\bar L_i\,,
\label{eq:standard-flow}
\ee
with
\be\ba\label{coe}
(a_{-1},a_0,a_1)&=\frac{-\pi i}{\sin(\theta_0+\frac{u_0}{L})}(1,-2\cos(\theta_0+\frac{u_0}{L}),1)\,,\\
(\bar a_{-1},\bar a_0,\bar a_1)&=\frac{-\pi i}{\sin(\theta_0-\frac{u_0}{L})}(1,2\cos(\theta_0-\frac{u_0}{L}),1)\,.
\ea
\ee
Requiring the modular flow to be \textit{timelike} inside $D[\mathcal A]$ selects $\xi_+$. Applying the Rindler method, one can show its bifurcating surface matches the RT surface, a geodesic connecting the two endpoints $\p\mathcal{A}$. 

The second vector field ($\xi_-$), which we shall denote by $\zeta^\prime$ and $\xi^\prime$, is obtained by flipping the sign of the $\bar a_i$ coefficients. This makes it \textit{spacelike}. Applying the Rindler method, requires us to determine the bifurcating surface $\gamma_{\xi^\prime}$. Solving $\xi^\prime\big|_{\gamma_{\xi^\prime}}=0$ leads to
\be
\gamma_{\xi'}:r=-\frac{L \left(\sin\theta+\cos \theta \cot \theta_0 \cot \frac{u}{L} \tan \frac{u_0}{L} \right)}{\sin \theta \cot \frac{u}{L}-\cos \theta \cot \theta_0 \tan \frac{u_0}{L}}\,,\csc\theta_0\sin\frac{u_0}{L}-\sin\theta\sin\frac{u}{L}-\cos\frac{u}{L}\cos\theta\tan\frac{u_0}{L}\cot\theta_0=0\,.
\label{eq:fix-p}
\ee
As proved in the next subsection, this bifurcating surface consists of two disconnected branches
\be\label{split}
\gamma_{\xi'}=\gamma_{\xi'}^+\cup \gamma^-_{\xi'}\,,\quad \gamma_{\xi'}^+\cap \gamma^-_{\xi'}=\emptyset\,.
\ee
To construct the swing surface, we need two null geodesics (ropes) anchoring on $\p\mathcal{A}$ and tangent to $\xi^\prime$. Using the metric \eqref{gBondi-AdS}, one can show $\gamma_\pm=\{u=\pm u_0,\theta=\pm\theta_0\}$ satisfy such requirements. We shall shortly comment on whether this choice is unique. The finite bench $\hat\gamma$ is determined by the intersection between these curves
\be\label{int:P}
P_\pm\equiv\gamma_\pm\cap\gamma_{\xi'}=\{r=\pm\frac{L\sin\frac{2u_0}{L}}{\cos2\theta_0-\cos\frac{2u_0}{L}}\,,u=\pm u_0\,,\theta=\pm\theta_0\}\,.
\ee
Our goal is to compute the geodesic length between $P_+$ and $P_-$ in order to determine \eqref{eq:Rindler-prop}. We do this next using embedding coordinates.

\subsubsection{Embedding space}

AdS$_3$ is the hyperbola $-(T^1)^2-(T^2)^2+(X^1)^2+(X^2)^2=-L^2$ in $\mathbb{R}^{2,2}$. The geodesic length $(L_{\mt{XY}}(\gamma))$ between two points $X$ and $Y$ in embedding space satisfies
\be\label{LXY}
\cosh\frac{L_{\mt{XY}}}{L}=-\frac{X\cdot Y}{L^2}\,.
\ee
where $X\cdot Y$ stands for the inner product of vectors $X$ and $Y$ in $\mathbb{R}^{2,2}$. Thus, if we describe the swing surface in embedding space, we can use \eqref{LXY} to determine the bench length  $L_{{P}_+{P}_-}$.

The global Bondi coordinates used in \eqref{gBondi-AdS} are related to the embedding coordinates via
\be
\ba\label{embed-global}
T^1&=L\cos\frac{u}{L}-r\sin\frac{u}{L}\,,\quad T^2=r\cos\frac{u}{L}+L\sin\frac{u}{L}\,,
\\X^1&=r\cos\theta\,,\quad X^2=r\sin\theta\,.
\ea
\ee
This fixes the corners of the boundary causal diamond $\p\mathcal{A}=\{X_-,X_+\}$ and $\p\mathcal{A}^\prime=\{X^\prime_-,X^\prime_+\} $ to be
\be
X_\pm=\left(\mp\sin\frac{u_0}{L},\cos\frac{u_0}{L},\cos\theta_0,\pm\sin\theta_0\right)\,,\quad X'_\pm=\left(\mp\sin\theta_0,\cos\theta_0,\cos\frac{u_0}{L},\pm\sin\frac{u_0}{L}\right)\,.
\ee
The null ropes $\gamma_\pm$ are two straight lines in the embedding space tangent to $X_\pm$,
\be
\gamma_\pm: X^\mu(\lambda)=(L\cos\frac{u_0}{L},\pm L\sin\frac{u_0}{L},0,0)+\lambda X_\pm^\mu\,.
\ee
The bench $\gamma_{\xi'}$ is the intersection of the hyperbola with the plane spanned by vectors $X'_\pm$. This can be shown as follows. 

\paragraph{Geodesics in embedding space.} A geodesic $X(\lam)$ in $\mathbb{R}^{2,2}$ satisfies
\be\label{eq:geo}
\Ddot{X}=f(\lam)X\,,\quad X\cdot X=-L^2\,
\ee
for some function $f(\lam)$. Differentiating the hyperbola equation twice, one gets
\be
X \cdot \Dot{X}=0\,,\quad X \cdot \Ddot{X}+\Dot{X}\cdot \Dot{X}=0\,.
\ee
Projecting the geodesic equation \eqref{eq:geo} over $X^\mu$, one gets
\begin{equation}
    f(\lam) = \frac{X\Ddot{X}}{X^2}=\frac{\dot{X}^2}{L^2} \Rightarrow f'(\lam)=\frac{2\Dot{X}\Ddot{X}}{L^2}=\frac{2f(\lam)X\Dot{X}}{L^2}=0\,.
\ee
Therefore $f(\lam)$ is a constant, which we choose to be one for a spacelike geodesic. Solving \eqref{eq:geo} gives
\begin{equation}
    X(\lam) = v_1\,e^\lambda + v_2\,e^{-\lambda}\,,
\end{equation}
for a pair of vectors $v_1$ and $v_2$ on $\mathbb{R}^{2,2}$. Satisfying the hyperbola constraint requires both $v_i$ to be null and $2v_1\cdot v_2=-L^2$. In fact, observe that these two null vectors are the coordinates of the intersection between $X(\lam)$ and the boundary of AdS$_3$. More precisely, $X(\lam)$ asymptotes to $v_1$ as $\lam\to+\infty$ and $v_2$ as $\lam\to-\infty$.

Using this discussion, consider now the geodesic $\gamma_{\xi'}$. Its intersection with $\p\text{AdS}_3$ is at $\p\mathcal{A}'$, as can be checked explicitly using \eqref{eq:fix-p}. Therefore, we need to choose $v_1\propto X_-',v_2\propto X_+'$ or $v_1\propto X_+',v_2\propto X_-'$. This leads to
\be\ba\label{gammax-global}
\gamma^\pm_{\xi'}: X(\lambda)=L\frac{e^{-\lambda}X'_\pm- e^{\lambda}X'_{\mp}}{\sqrt{2X'_+\cdot X'_-}}\,,\quad X'_+\cdot X'_-=\cos\frac{2u_0}{L}-\cos2\theta_0>0\,.
\ea\ee
The two solutions are not equivalent but represent two disconnected branches. Since they are related by $X_{\gamma^+_{\xi'}}(\lam)=-X_{\gamma^-_{\xi'}}(-\lam)$, they lie on different branches of the hyperbola due to the minus sign. It is easy to see that $\gamma^+_{\xi'}$ ($\gamma^-_{\xi'}$) starts from the upper (lower) corner $X'_+$ ($X'_-$) of the boundary causal diamond when $\lam\to-\infty$ and dives into the bulk. When $\lam\to+\infty$, $\gamma^+_{\xi'}$ ($\gamma^-_{\xi'}$) ends on the boundary at the antipodal point of the lower (upper) corner $-X'_-$($-X'_+$). 

Plugging the bulk intersection points $P_\pm$ \eqref{int:P} into \eqref{embed-global}, we find both lie on the branch $\gamma^-_{\xi'}$. Using \eqref{LXY}, the geodesic length between $P_\pm$ equals \footnote{We suppress the absolute value for the positivity of the length here and below.}
\be\label{LPP}
\boxed{
L_{{P}_+{P}_-}=L\log\frac{\sin(\theta_0+u_0/L)}{\sin(\theta_0-u_0/L)}\,.
}
\ee
The calculation of this gauge invariant quantity is the main outcome of this section. Before moving to other examples or exploring its microscopic interpretation, we shall discuss whether the choice of null ropes $\gamma_\pm$ is unique.

\subsubsection{Light sheaf ambiguity}

Within flat holography, it was pointed out in \cite{Godet:2019wje} that the choice of null rope is not unique. Similarly, within our AdS$_3$ set-up, we find the existence of a family of null ropes tangent to $\xi^\prime$ anchoring on the boundary at each point of $\p\mathcal{A}$. This construction leads to a light sheaf. We thus extend the observation of \cite{Godet:2019wje} to AdS$_3$.

This light sheaf structure can be determined as follows. The vector $\xi^\prime$ has two horizons $\mathcal{N}_\pm$ obtained by solving $(\xi^\prime)^2=0$
\be
\mathcal{N}_\pm=\Big\{r=\frac{L\sin\frac{u\mp u_0}{L}}{\cos(\theta\mp\theta_0)-\cos\frac{u\mp u_0}{L}}\Big\}\,. 
\ee
As reviewed in section \ref{sec:swing}, the null rope on each horizon is obtained by requiring its tangent vector to be proportional to $\xi^\prime$. When solving $\frac{dx^\mu}{ds}\big|_{\mathcal{N}_\pm}\propto\xi'$, we find
\be
\gamma^{(\alpha_\pm)}=\Big\{\tan\frac{u\mp u_0}{2L}=-\alpha_\pm\tan\frac{\theta\mp\theta_0}{2}\Big\}\cap\mathcal{N}_\pm\,.
\ee
Both curves are anchored at $\p\mathcal{A}$ since $\gamma^{(\alpha_\pm)}\cap\mathcal{B}_0=\{X_\pm\}$ for all $\alpha_\pm$. Thus, for each corner in $\p\mathcal{A}$, we find a family of null ropes parameterised by $\alpha_\pm$. 

As originally argued in \cite{Godet:2019wje} in the context of a vanishing cosmological constant, these degrees of freedom $(\alpha_\pm)$ originate from the fact that one can perform global symmetry transformations leaving $\p\mathcal{A}$ invariant. There are six isometries in $\SO(2,2)$, while requiring $\p\mathcal{A}$ to be invariant imposes four constraints. This provides a counting justification for their existence. They can be mapped to cut-off related information, as we discuss below.

Given this family of null ropes, their intersection with the bifurcating surface determines the new bench points $P^{(\alpha)}_\pm$
\be
P^{(\alpha)}_\pm\equiv\gamma^{(\alpha_\pm)}\cap\gamma_{\xi'}=\Big\{\tan\theta=\pm\frac{(1+\alpha^2_\pm)\sin\theta_0+2\alpha_\pm\cos\theta_0\tan\frac{u_0}{L}}{(1+\alpha_\pm^2)\cos\theta_0+2\alpha_\pm\cot\frac{u_0}{L}\sin\theta_0}\Big\}\cap\gamma_{\xi'}\,.
\ee
Using \eqref{LXY}, their geodesic length equals
\be\label{LPPa}
L_{{P}^{(\alpha)}_+{P}^{(\alpha)}_-}=L\log\frac{(1+\alpha_+)(1+\alpha_-)\sin(\theta_0+u_0/L)}{(1-\alpha_+)(1-\alpha_-)\sin(\theta_0-u_0/L)}\,.
\ee
Notice not all $\alpha_\pm$ are allowed, since reality of \eqref{LPPa} requires 
\be\label{cond1}
\frac{(1+\alpha_+)(1+\alpha_-)}{(1-\alpha_+)(1-\alpha_-)}>0\,.
\ee
This is equivalent to requiring $P_\pm^{(\alpha)}$ to sit on the same branch of the fixed points. Thus, extra requirements must be imposed on the members of the light sheaf. Even though these were determined by solving a local equation at the bifurcating surfaces $\mathcal{N}_\pm$, the null ropes are anchored to the boundary. In AdS/CFT, it is meaningful to encode the boundary data in the bulk cut-off surface $\mathcal{B}_\epsilon$ defined at $r=\epsilon^{-1}$. Next, we discuss what $\alpha_\pm$ encode in $\mathcal{B}_\epsilon$.

The cut-off surface $\mathcal{B}_\epsilon$ is intersected by the null ropes $\gamma^{(\alpha_\pm)}$ at the two bulk points
\be
\gamma^{(\alpha_\pm)}\cap\mathcal{B}_\epsilon=\Big\{u_\pm^\epsilon=\pm u_0+\frac{2L^2\alpha_\pm^2\epsilon}{\alpha_\pm^2-1}+O(\epsilon^2),~\theta_\pm^\epsilon=\pm\theta_0-\frac{2L\alpha_\pm\epsilon}{\alpha_\pm^2-1}+O(\epsilon^2)\Big\}\,.
\label{eq:cut-ropes}
\ee
Thus, $\alpha_\pm$ parameterise how the different members of the light sheaf determine a causal boundary in $\mathcal{B}_\epsilon$. To make this point sharper, let $\delta u^\epsilon_\pm = u^\epsilon_\pm \mp u_0$ denote the change in time between the cut-off surface and the boundary along the null ropes labelled by $\alpha_\pm$ for each endpoint $\pm u_0$ at $\p\mathcal{A}$. Notice how different null ropes induce different changes $\delta u^\epsilon_\pm $ within $\mathcal{B}_\epsilon$. Let us introduce a time cut-off scale $\epsilon_u = \delta u^\epsilon_- - \delta u^\epsilon_+$ to quantify such difference. Similarly, we can introduce $\delta \theta^\epsilon_\pm = \theta^\epsilon_\pm \mp \theta_0$ and its associated cut-off $\epsilon_\theta = \delta \theta^\epsilon_- - \delta \theta^\epsilon_+$. Using \eqref{eq:cut-ropes}, these cut-offs satisfy
\be\label{cut-alpha}
\frac{\epsilon_\theta}{\epsilon_u}=-\frac{1+\alpha_+\alpha_-}{L(\alpha_++\alpha_-)}\,.
\ee
The condition \eqref{cond1} can be rewritten in terms of both cut-offs at $\mathcal{B}_\epsilon$ as
\be\label{cond-cutoff}
\frac{1}{\mathcal{N}(\epsilon_u,\epsilon_\theta)}\equiv \frac{L\epsilon_\theta-\epsilon_u}{L\epsilon_\theta+\epsilon_u}>0 \quad \Leftrightarrow \quad L^2\epsilon_\theta^2-\epsilon_u^2>0\,.
\ee
Thus, just as the original interval in the boundary was chosen to be spacelike, the cut-offs at the surface $\mathcal{B}_\epsilon$ should preserve the same causality relation. This provides a further physical justification for the positivity of the bench length \eqref{LPPa}. This result also stresses the length of the bench can be written as
\begin{equation}
\boxed{
\exp \left(-\frac{L_{{P}^{(\alpha)}_+{P}^{(\alpha)}_-}}{L}\right) = \mathcal{N}(\epsilon_u,\,\epsilon_\theta)\,\frac{\sin(\theta_0-u_0/L)}{\sin(\theta_0+u_0/L)}
}
\label{eq:global-bench-sheaf}
\end{equation}
This separates the interval dependence from the light-sheaf dependence, the latter entering
only through the cutoff ratio $\mathcal{N}(\epsilon_u,\epsilon_\theta)$.

\subsection{Poincar\'e AdS$_3$}
\label{sec:poincare}

We perform a similar analysis in Poincar\'e AdS$_3$, whose conformal boundary is a plane. Mapping the Poincar\'e coordinates $(U,V,z)$  to Bondi gauge
\be
U=x+\frac{u}{L}-\frac{L}{r}\,,\quad V=x-\frac{u}{L}+\frac{L}{r}\,,\quad z=\frac{L}{r}\,,
\ee
transforms the metric element to
\be 
ds^2 =\frac{L^2}{z^2}(dz^2+dUdV)=-\frac{r^2}{L^2}du^2-2dudr+r^2dx^2\,.
\ee
Consider the spacelike boundary interval 
\be
\mathcal{A}: (x_1,u_1)\to(x_2,u_2)\,,\quad \text{satisfying} \quad (x_2-x_1)^2-\frac{(u_2-u_1)^2}{L^2}>0\,.
\ee
As in global AdS$_3$, there exist two boundary vector fields $\zeta_\pm$ preserving the causal diamond of $\mathcal{A}$. These differ by the sign of their right mover components. Their bulk extensions $\xi_\pm$ are linear combinations of the two $\mathfrak{sl}(2,\mathbb{R})$ isometries
\be
\ba
L_{j}&=-\frac{L}{2}\left(x+\frac{u}{L}\right)^{j+1}\p_u+\frac{(j+1)[r(x+\frac{u}{L})^{j}-jL]}{2}\p_r-\frac{1}{2}\left[\left(x+\frac{u}{L}\right)^{j+1}-\frac{(j+1)L(x+\frac{u}{L})^j}{r}\right]\p_x\,,\\
\bar L_{j}&=\frac{L}{2}\left(x-\frac{u}{L}\right)^{j+1}\p_u+\frac{(j+1)[r(x-\frac{u}{L})^{j}+jL]}{2}\p_r-\frac{1}{2}\left[\left(x-\frac{u}{L}\right)^{j+1}+\frac{(j+1)L(x-\frac{u}{L})^j}{r}\right]\p_x\,,
\ea
\ee
with $j=-1,0,1$. While the bifurcating surface of $\xi_+$ leads to the RT surface, here we study $\xi^\prime=\xi_-$
\be
\xi'=\sum_{j=-1}^1a_jL_j-\bar a_j\bar L_j
\ee
with
\be
(a_{-1},a_0,a_1)=\frac{2\pi}{U_{12}}(U_1U_2,-(U_1+U_2),1)\,,\quad (\bar a_{-1},\bar a_0,\bar a_1)=-\frac{2\pi}{V_{12}}(V_1V_2,-(V_1+V_2),1)\,,
\ee
where $U_i=x_i+u_i/L,V_i=x_i-u_i/L$. Following the same steps as in the global AdS$_3$ discussion, the bifurcating surface $\gamma_{\xi'}$ and the family of null ropes (light sheaf) $\gamma^{(\alpha_i)}$ starting from $\p\mathcal{A}$ and being tangent to $\xi'$ can be determined to be
\be\label{bifur-Poincare}
\gamma_{\xi'}: r=\frac{2L^2(u-u_1)}{(u-u_1)^2-L^2(x-x_1)^2}=\frac{2L^2(u-u_2)}{(u-u_2)^2-L^2(x-x_2)^2}\,,
\ee
and
\be\label{rope-Poincare}
\gamma^{(\alpha_i)}:r=\frac{2L^2(u-u_i)}{(u-u_i)^2-L^2(x-x_i)^2}\,,u=u_i-L\alpha_i(x-x_i)\,,\quad i=1,2\,.
\ee
The null ropes intersect $\gamma_{\xi'}$ at two points $P^{(\alpha_i)}=\gamma^{(\alpha_i)}\cap\gamma_{\xi'}$. Their geodesic distance can be computed using \eqref{LXY}. To do so, map the planar Bondi AdS coordinates to the embedding coordinates
\be
\ba
T^1=\frac{2L^2u+r(L^4-u^2+L^2x^2)}{2L^3}\,,& \quad T^2=\frac{ru}{L}-L \\
X^2=\frac{-2L^2u+r(L^4+u^2-L^2x^2)}{2L^3}\,, & \quad X^1=rx\,.
\ea
\ee
This leads to
\be\label{length}
L_{P^{(\alpha_1)}P^{(\alpha_2)}}=L\log\frac{U_{12}(1+\alpha_1)(1+\alpha_2)}{V_{12}(1-\alpha_1)(1-\alpha_2)}\,.
\ee
The parameters $\alpha_i$ can be traded with UV cut-off dependencies by keeping track of the intersections of the null ropes with the cut-off surface $\mathcal{B}_\epsilon$ located at $r=\epsilon^{-1}$. This determines
\be
  \gamma^{(\alpha_i)}\cap\mathcal{B}_\epsilon=\Big\{u_i^\epsilon=u_i+\frac{2L^2\alpha_i^2\epsilon}{\alpha_i^2-1},x_i^\epsilon=x_i-\frac{2L\alpha_i\epsilon}{\alpha_i^2-1}\Big\}\,.
\ee
Defining the UV cut-offs $\epsilon_u,\epsilon_x$ to be the difference of the extension in the $u,x$ directions between $\mathcal{A}$ and $\mathcal{A}_\epsilon$, one derives an analogous relation to \eqref{cut-alpha}
\be\label{alpha:Poincare}
\frac{\epsilon_x}{\epsilon_u}=-\frac{1+\alpha_1\alpha_2}{L(\alpha_1+\alpha_2)}\,.
\ee
This allows us to write the bulk bench length as
\begin{equation}
\boxed{
\exp \left(-\frac{L_{{P}^{(\alpha_1)}{P}^{(\alpha_2)}}}{L}\right) = \mathcal{N}(\epsilon_u,\,\epsilon_x)\,\frac{V_{12}}{U_{12}}
}
\label{eq:poincare-bench-sheaf}
\end{equation}
As a cross-check, notice the limit of small interval sizes in global AdS$_3$ (see \eqref{eq:global-bench-sheaf}) matches the above Poincar\'e answer, as it should, since such small intervals are not sensitive to the AdS scale $L$.

\subsection{BTZ black hole}
\label{sec:BTZ}

Our final example of an AdS$_3$ swing surface will be for a rotating BTZ black hole geometry with metric
\be
ds^2=\frac{L^2r^2dr^2}{(r^2-r_+^2)(r^2-r_-^2)}-\frac{(r^2-r_+^2)(r^2-r_-^2)dt^2}{L^2r^2}+r^2\left(d\phi-\frac{r_+r_-}{Lr^2}dt\right)^2\,.
\ee
$r_\pm$ are the outer and inner horizon radii. Working in the Bondi gauge helps in taking the flat limit. For the region outside the outer horizon, the coordinate transformation implementing that gauge is
\be\label{map:bondi-btz}
t=u+\frac{L^2(r_-\log\frac{r+r_-}{r-r_-}-r_+\log\frac{r+r_+}{r-r_+})}{2(r_+^2-r_-^2)}\,,\quad \phi=\theta+\frac{L(r_+\log\frac{r+r_-}{r-r_-}-r_-\log\frac{r+r_+}{r-r_+})}{2(r_+^2-r_-^2)}\,,
\ee
while the metric becomes
\be
ds^2=-\frac{r^2-r_+^2-r_-^2}{L^2}du^2-2dudr-\frac{2r_+r_-}{L}dud\theta+r^2d\theta^2\,.
\ee
The six $\mathfrak{so}(2,2)$ isometry generators are
\be\ba
L_{\pm 1}&=-\frac{L^2e^{\frac{\pm(r_+-r_-)(L\theta+u)}{L^2}}}{2(r_+-r_-)}(\p_u\mp\frac{(r_+-r_-)(r-r_{\pm})(r+r_{\mp})}{L^2r}\p_r+\frac{r\mp(r_+-r_-)}{Lr}\p_\theta)\,,\\
L_0&=-\frac{L^2}{2(r_+-r_-)}(\p_u+\frac{1}{L}\p_\theta)\,,\\
\bar L_{\pm 1}&=-\frac{L^2e^{\frac{\pm(r_++r_-)(L\theta-u)}{L^2}}}{2(r_++r_-)}(\p_u\pm\frac{(r_++r_-)(r\pm r_+)(r\pm r_-)}{L^2r}\p_r-\frac{r\pm(r_++r_-)}{Lr}\p_\theta)\,,\\
\bar L_0&=\frac{L^2}{2(r_++r_-)}(\p_u-\frac{1}{L}\p_\theta)\,.
\ea\ee
Choosing the same spacelike boundary interval
\be
\mathcal{A}:(-u_0,-\theta_0)\to(u_0,\theta_0)\,,
\ee
we find the same structure as in previous examples. There are two vector fields preserving the boundary causal diamond. Both have a unique bulk extension. One leads to the RT bifurcating surface. The second one is obtained by flipping the sign of the boundary right moving components. Its bulk extension is given by
\be
\xi^\prime=\sum_{i=-1}^1a_iL_i-\bar a_i\bar L_i
\ee
with
\be
\ba
(a_{-1},a_0,a_1)&=\frac{\pi}{\sinh\frac{(r_+-r_-)(L\theta_0+u_0)}{L^2}}\left(1,-2\cosh\frac{(r_+-r_-)(L\theta_0+u_0)}{L^2},1\right)\,,\\
(\bar a_{-1},\bar a_0,\bar a_1)&=\frac{\pi}{\sinh\frac{(r_++r_-)(L\theta_0-u_0)}{L^2}}\left(1,2\cosh\frac{(r_++r_-)(L\theta_0-u_0)}{L^2},1\right)\,.
\ea
\ee
As for global AdS$_3$, $\gamma_\pm=\{u=\pm u_0,\theta=\pm\theta_0\}$ are two null ropes tangent to $\xi'$ and anchored on $\p\mathcal{A}$. 
By solving for the intersection between such ropes and the bifurcating surface $\gamma_{\xi'}$, we find
\be\label{int:btz}
P_\pm=\gamma_\pm\cap\gamma_{\xi'}=\Big\{r=\pm\frac{r_+\sinh\frac{2r_+u_0-2Lr_-\theta_0}{L^2}-r_-\sinh\frac{2r_-u_0-2Lr_+\theta_0}{L^2}}{\cosh\frac{2r_+u_0-2Lr_-\theta_0}{L^2}-\cosh\frac{2r_-u_0-2Lr_+\theta_0}{L^2}},u=\pm u_0,\theta=\pm\theta_0\Big\}\,.
\ee
To compute the geodesic distance between $P_+$ and $P_-$, we use the embedding space.

\subsubsection{Embedding space}

The BTZ black hole is a quotient of AdS$_3$ \cite{Banados:1992gq}. There exist different maps from embedding coordinates to BTZ depending on the bulk region of spacetime under consideration. For example, defining
\be
\alpha=\frac{r_+t}{L^2}-\frac{r_-\phi}{L}\,,\quad \beta=\frac{r_+\phi}{L}-\frac{r_-t}{L^2}\,,\quad A(r)=\sqrt{\frac{r^2-r_-^2}{r_+^2-r_-^2}}\,,\quad B(r)=\sqrt{\frac{r^2-r_+^2}{r^2_+-r^2_-}}\,,
\ee
for the region \textit{outside} the outer horizon, this map is \cite{Banados:1992gq,Balasubramanian:2019qwk}
\be\ba\label{emb-btz:out}
T^1=LB(r)\sinh\alpha\,,~T^2=LA(r)\cosh\beta\,,~X^1=LB(r)\cosh\alpha\,,~X^2=LA(r)\sinh\beta\,,
\ea\ee
while for the region \textit{between} both horizons, it is
\be\ba
T^1=L\sqrt{-B(r)^2}\cosh\alpha\,,~T^2=LA(r)\cosh\beta\,,~X^1=L\sqrt{-B(r)^2}\sinh\alpha\,,~X^2=LA(r)\sinh\beta\,.
\ea\ee
More generally, different spacetime regions correspond to different sign assignments of the embedding lightcone coordinates
\be
X_i^\pm=X^i\pm T^i\,,\quad i=1,2\,.
\label{eq:signs}
\ee
This sign bookkeeping will be used below to locate the fixed curve in the maximally extended
geometry.

Rewriting the outside map \eqref{emb-btz:out} in Bondi gauge by plugging in \eqref{map:bondi-btz} gives
\be\ba
T^1&=\frac{L(r\sinh\bar\alpha-r_+\cosh\bar\alpha)}{\sqrt{r_+^2-r_-^2}}\,,\quad T^2=\frac{L(r\cosh\bar\beta+r_-\sinh\bar\beta)}{\sqrt{r_+^2-r_-^2}}\,,
\\
X^1&=\frac{L(r\cosh\bar\alpha-r_+\sinh\bar\alpha)}{\sqrt{r_+^2-r_-^2}}\,,\quad X^2=\frac{L(r\sinh\bar\beta +r_-\cosh\bar\beta)}{\sqrt{r_+^2-r_-^2}}\,,
\ea
\ee
where
\be
\bar\alpha=\frac{r_+u}{L^2}-\frac{r_-\theta}{L}\,,\quad\bar\beta=\frac{r_+\theta}{L}-\frac{r_-u}{L^2}\,.
\ee
This identifies the embedding coordinates for the boundary causal diamond corners
\begin{equation}
\begin{aligned}
  X_\pm &=L(\pm\sinh\alpha_0,\cosh\beta_0,\cosh\alpha_0,\pm\sinh\beta_0)\,, \qquad \text{left \& right corners} \\
  X^\prime_\pm &=L(\pm\sinh\beta_0,\cosh\alpha_0,\cosh\beta_0,\pm\sinh\alpha_0)\,, \qquad \text{lower \& upper corners}
\end{aligned}
\label{UL-BTZ}
\end{equation}
where
\be
\alpha_0=\frac{r_+u_0}{L^2}-\frac{r_-\theta_0}{L}\,,\quad \beta_0=\frac{r_+\theta_0}{L}-\frac{r_-u_0}{L^2}\,.
\ee
Since our interval is spacelike and we chose $u_0,\,\theta_0>0$, it follows $\beta_0 > 0$ and $\beta_0 > \alpha_0$. However, since $\alpha_0 = \frac{r_-}{L}\left(\frac{u_0}{L}-\theta_0\right) + \frac{r_+-r_-}{L^2} u_0$, this can be either positive or negative. We shall comment on the consequences of this fact below.

Next, we discuss the null ropes $\gamma_\pm$ in $\mathbb{R}^{2,2}$. These are parametrized as
\be
\begin{aligned}
\gamma_\pm: X_\pm(\lambda)&=L\sqrt{\frac{r_++r_-}{r_+-r_-}}\left(-\frac{r_+e^{\mp\alpha_0}}{r_++r_-},\frac{r_+\cosh\beta_0\pm r_-\sinh\beta_0}{r_++r_-},\frac{r_+e^{\mp\alpha_0}}{r_++r_-},\frac{r_-\cosh\beta_0\pm r_+\sinh\beta_0}{r_++r_-}\right) \\
& +\lambda X_\pm\,.
\end{aligned}
\ee
Following the discussion leading to \eqref{gammax-global}, the bifurcating surface in the current case takes the same form with $X'_\pm$ given by \eqref{UL-BTZ}: 
\be
\gamma^\pm_{\xi'}: X(\lam)=L\frac{e^{-\lam}X'_\pm-e^\lam X'_\mp}{\sqrt{2X'_+\cdot X'_-}}\,,\quad X'_+ \cdot X'_-=L^2(\cosh2\beta_0-\cosh2\alpha_0)>0\,.
\label{eq:BTZ-curve}
\ee

To compute the geodesic distance, the intersection between $\g_\pm$ and $\gamma_{\xi'}$ in embedding space is required. It is natural to express \eqref{int:btz} in embedding coordinates. However, this is subtle since the map depends on whether such points lie outside or inside the outer (and inner) horizons. In fact, for large black holes with $r_+\sim L$ and $u_0 \ll L$, such intersections satisfy $|r_{\text{P}_\pm}|\sim O(1)\ll r_+$. Thus the canonical swing surface can leave the exterior BTZ patch and probe non-exterior regions of the
maximally extended geometry. The precise region must be determined from the embedding light-cone signs \eqref{eq:signs}.

Instead of dealing with the different embedding maps, we use an argument developed in \cite{Apolo:2020bld} to compute the length $L_{{P}_+{P}_-}$. Since the \textit{geodesic} length between the two intersecting points is the \textit{extremal} length between the two ropes, we extremize
\be
L\cosh^{-1}\left(-\frac{X_+(\lambda_+)\cdot X_-(\lambda_-)}{L^2}\right)
\ee
with respect to $\lam_\pm$, finding
\be\label{length:btz}
L_{{P}_+{P}_-}=L\log\frac{C_1+\sqrt{C_1^2-C_2^2}}{C_2}=L\log\frac{\sqrt{C_1+C_2}+\sqrt{C_1-C_2}}{\sqrt{C_1+C_2}-\sqrt{C_1-C_2}}\,,
\ee
where
\be
\ba
C_1&=(r_++r_-)^2\cosh(2\alpha_0+2\beta_0)+(r_+-r_-)^2\cosh(2\alpha_0-2\beta_0)-2(r_+^2+r_-^2)\,,
\\C_2&=2(r_+^2-r_-^2)(\cosh2\beta_0-\cosh2\alpha_0)\,.
\ea
\ee
Using the identities
\be
C_1\pm C_2=2((r_++r_-)\sinh(\alpha_0+\beta_0)\pm(r_+-r_-)\sinh(\beta_0-\alpha_0))^2\,,
\ee
\eqref{length:btz} simplifies to
\be
\label{length:btz2}
\boxed{
L_{ P_+ P_-} =L\log\frac{\beta_+\sinh\frac{2\pi}{\beta_+}(\theta_0+u_0/L)}{\beta_-\sinh\frac{2\pi}{\beta_-}(\theta_0-u_0/L)}\,,
}
\ee
where $r_\pm$ were rewritten in terms of the inverse chiral temperatures $\beta_\pm$ via
\be
\beta_\pm=\frac{2\pi L}{r_+\mp r_-}\,.
\label{eq:chiralT}
\ee

In earlier examples, we already pointed out the existence of a family of null ropes properly anchoring to the boundary $\p\mathcal{A}$. We also find the same light sheaf structure in the BTZ geometry. The null rays tangent to $\xi'$ and ending on the boundary at $X_\pm$ are given by
\be
\gamma^{(\alpha_\pm)}: X_\pm(\lambda)=L(c_\pm,\cosh\alpha_\pm,-c_\pm,\sinh\alpha_\pm)+\lambda X_\pm\,,
\ee
where
\be
c_\pm=-e^{\mp\alpha_0}\cosh\left(\alpha_\pm\mp\beta_0\right)\,.
\ee
Denoting the intersection between $\gamma^{(\alpha_\pm)}$ with the bifurcating surface as $P^{(\alpha_\pm)}_\pm$, their geodesic distance equals the minimal distance between $\gamma^{(\alpha_+)}$ and $\gamma^{(\alpha_-)}$. This leads to
\be\label{length-btz}
L_{{P}_+^{(\alpha_+)}{P}_-^{(\alpha_-)}}=L\left(\log\frac{\sinh\frac{2\pi}{\beta_+}(\theta_0+u_0/L)}{\sinh\frac{2\pi}{\beta_-}(\theta_0-u_0/L)}+\alpha_++\alpha_-\right)\,.
\ee
We can trade the dependence on $\alpha_\pm$ with the bulk cut-offs $\epsilon_u$ and $\epsilon_\theta$ introduced at the bulk cut-off surface $\mathcal{B}_\epsilon$ defined at $r=\epsilon^{-1}$. In this case, we find the relation
\be\label{cut-btz}
\delta \equiv \frac{\epsilon_u}{\epsilon_\theta}=\frac{L(r_-\cosh\frac{\alpha_++\alpha_-}{2}-r_+\sinh\frac{\alpha_++\alpha_-}{2})}{r_+\cosh\frac{\alpha_++\alpha_-}{2}-r_-\sinh\frac{\alpha_++\alpha_-}{2}} \Leftrightarrow \alpha_+ + \alpha_- = \log \left[\left(\frac{r_++r_-}{r_+-r_-} \right)\left(\frac{L-\delta}{L+\delta} \right)\right] 
\ee
allowing us to rewrite \eqref{length-btz} as
\begin{equation}
\boxed{
  L_{{P}_+^{(\alpha_+)}{P}_-^{(\alpha_-)}}=L\left[\log\frac{\beta_+\sinh\frac{2\pi}{\beta_+}(\theta_0+u_0/L)}{\beta_-\sinh\frac{2\pi}{\beta_-}(\theta_0-u_0/L)}\left(\frac{L-\delta}{L+\delta} \right)\right]
}
\label{eq:BTZ-bench-leaf}
\end{equation}

\paragraph{Bifurcating surface in the maximally extended spacetime} As mentioned earlier, the bench may lie behind the outer horizon. It is worth explaining this in more detail. The Penrose diagram for the maximally extended rotating BTZ spacetime is shown in figure \ref{Penrose} (see \cite{Banados:1992gq,Balasubramanian:2019qwk}, for example). 

\begin{figure}[h]
\centering

\begin{minipage}{0.38\textwidth}
    \includegraphics[width=\linewidth]{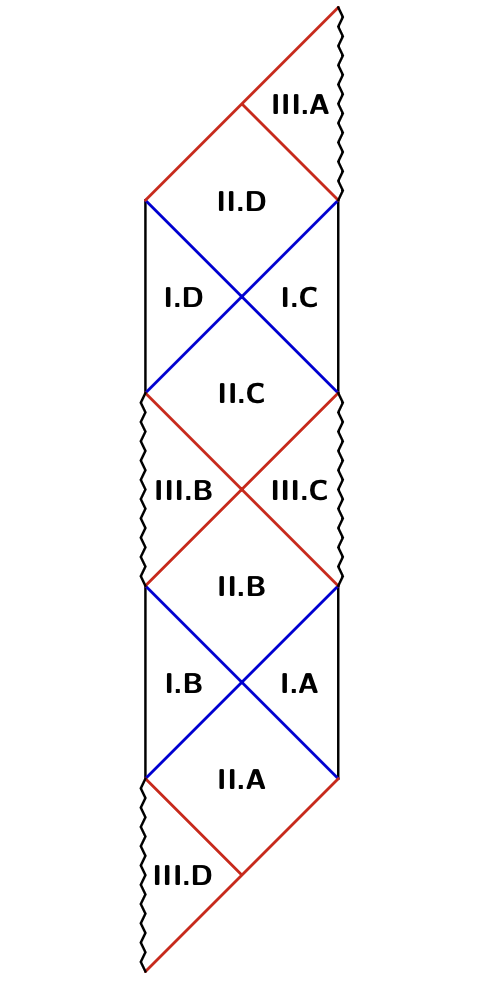}
\end{minipage}
\hfill
\begin{minipage}{0.5\textwidth}
    \begin{tabular}{c c c c c}
        Patch & $X_1^+$ & $X_1^-$ & $X_2^+$ & $X_2^-$  \\
        \hline
        \text{I.A} & $+$ & +& + & $-$\\
        \text{II.A} & $-$ & +& + & $-$\\
        \text{III.A} & - & +& + & +\\
        \text{I.B} & $-$ & $-$ & + & $-$\\
        \text{II.B} & + & $-$ & + & $-$\\
        \text{III.B} & + & $-$ & $-$ & $-$\\
        \text{I.C} & + & +& $-$ & +\\
        \text{II.C} & + & $-$ & $-$ & +\\
        \text{III.C} & + & $-$ & + & +\\
        \text{I.D} & $-$ & $-$ & $-$ & +\\
        \text{II.D} & $-$ & +& $-$ & +\\
        \text{III.D} & $-$ & +& $-$ & $-$\\
        
    \end{tabular}

\end{minipage}

\caption{Left: Penrose diagram for the maximally extended BTZ with angular momentum. Blue and red edges are outer and inner horizons respectively. The diagram is repeated infinitely in the vertical direction. Right: Sign of lightcone coordinates in each region.}
\label{Penrose}
\end{figure}

Since the signs of $X_i^\pm=X^i\pm T^i$ ($i=1,2$) determine the different spacetime regions, we can register which regions the curve passes through as $\l$ varies 
using the parameterisation of the bifurcating surface \eqref{eq:BTZ-curve}. Remember $\beta_0>0$ and take the branch $\gamma_{\xi'}^+$ as an example. This curve starts from $X_+^\prime$, located on the boundary of region I.A. As $\lam$ increases, the curve passes through the following sequence of regions, if $\alpha_0>0$
\be
\text{I.A}\to \text{II.B}\to \text{III.C}\to \text{II.C}\to \text{I.D}\,. \qquad (\alpha_0>0)
\ee
If $\alpha_0<0$,  the curve passes through the different sequence
\be
\text{I.A}\to \text{II.B}\to \text{III.B}\to \text{II.C}\to \text{I.D}\,. \qquad (\alpha_0<0)
\ee
The other branch $\gamma_{\xi'}^-$ goes downwards in the Penrose diagram and its trajectory can be studied similarly. The bench, which is bounded by $P_+$ and $P_-$, is a segment of the bifurcating surface. Due to the freedom of choosing $\alpha_\pm$, this segment could be arbitrary in principle. However, at fixed cutoff ratio, the relation \eqref{cut-btz} fixes $\alpha_++\alpha_-$. The residual opposite shift of $\alpha_+$ and $\alpha_-$ moves the two endpoints
along the fixed curve without changing the oriented length \eqref{length-btz}.

\subsection{Flat limit} 

The flat limit of the AdS bifurcation curve $\gamma_{\xi'}$ and its relation to the flat-space swing construction were studied in \cite{Fareghbal:2020dtq,Wen:2024yny}. Here we track the regulated bench length through this limit, first in the vacuum and then in two distinct limits of rotating BTZ. In the AdS Bondi gauge, the flat limit generically corresponds to
\begin{equation}
  u,\,\theta,\,r \quad \text{fixed} \quad \hat{\alpha}_\pm = L\,\alpha_\pm \,\,\text{fixed} \qquad L\to \infty
\label{eq:flat-rule}
\end{equation}
The scaling of $\alpha_\pm$ follows from requiring finiteness of the ending displacements of each rope at the radial cutoff when $L\to \infty$ (see \eqref{eq:cut-ropes}, for example).
When the background metric carries further scales, such as $r_\pm$, we discuss different scalings below.

Observe that while the flat limit \eqref{eq:flat-rule} of the vector fields $\xi_+$ leading to the RT bifurcation surface does \textit{not} exist, the corresponding limit for the vector fields $\xi^\prime$ is finite and satisfies
\begin{equation}
  \lim_{L\to\infty}\xi^\prime = \xi^{\text{flat}}\,,
\end{equation}
where $\xi^{\text{flat}}$ matches the bulk modular flow in Flat$_3$/CCFT$_2$ holography when the boundary interval is given by \eqref{interval}. For the corresponding observation at the boundary, see \cite{Caminiti:2026pma}. 
Furthermore, the bulk bench lengths are also smoothly connected when $\alpha_\pm$ scale as in \eqref{eq:flat-rule}. For example, the flat limit of the global bulk bench \eqref{LPPa}
\be
\lim_{L\to\infty}L_{P^{(\alpha)}_+P^{(\alpha)}_-}=2(u_0\cot\theta_0+\hat\alpha_++\hat\alpha_-)\,.
\ee
Combining \eqref{cut-alpha} with \eqref{eq:flat-rule} gives $\hat\alpha_++\hat\alpha_-=-\epsilon_u/\epsilon_\theta$ in the flat limit. With this identification, the
bench length divided by $4G_{\mt N}$ matches the result in \cite{Jiang:2017ecm} with $\epsilon_u,\epsilon_\theta$ being the UV cut-offs along the $u,\theta$ directions in the flat holography discussion\footnote{Notice the particular case $\alpha_\pm=0$ reproduces the original claim in \cite{Apolo:2020bld}.}. Similarly, the flat limit of \eqref{length} divided by $4G_{\mt N}$ with the choice $\alpha_1+\alpha_2=0$ reproduces \eqref{eq:bulk-flat}. 

\paragraph{Flat limit of BTZ.} The presence of the bulk scales $r_\pm$ in the BTZ black hole gives rise to different flat limits depending on how these parameters scale.

When $L\to\infty$ with $\hat r_+=\frac{r_+}{L} = \sqrt{M}$ and $r_-=-\frac{J}{2\sqrt{M}}$ fixed, the outer horizon is pushed to infinity and one focuses on the geometry between  horizons. This gives rise to the flat space cosmology, i.e. the shift-boost orbifold of $\mathbb{R}^{1,2}$ \cite{Cornalba:2002fi,Bagchi:2012xr}. The bench length reduces to
\be
\lim_{L\to\infty}L_{{P}_+{P}_-}=\sqrt{M}(2u_0+\frac{J}{M}\theta_0)\coth\sqrt{M}\theta_0-\frac{J}{M}\,.
\ee
This analysis can be extended to the entire light sheaf structure. Setting $L\,\alpha_\pm=\hat\alpha_\pm$ in \eqref{cut-btz} yields
\be\label{cut-fsc}
\hat\alpha_++\hat\alpha_-=-\frac{J}{M}-\frac{2\epsilon_u}{\epsilon_\theta}\,.
\ee
Plugging this into \eqref{length-btz} gives
\be\label{HEE:fsc}
\lim_{L\to\infty}L_{P_+^{(\alpha_+)}P_-^{(\alpha_-)}}=\sqrt{M}(2u_0+\frac{J}{M}\theta_0)\coth\sqrt{M}\theta_0-\frac{J}{M}-\frac{2\epsilon_u}{\epsilon_\theta}\,,
\ee
matching the flat holography result in \cite{Jiang:2017ecm}. Notice how the flat limit within the BTZ black hole stresses the relevant geometry being probed by the AdS$_3$ swing surfaces discussed in this work lies within the outer and the inner horizons of the original BTZ black hole, as we discussed in section \ref{sec:BTZ}.

There is a second inequivalent flat limit where both black hole horizons scale democratically $r_\pm=\sqrt{L}\hat r_\pm$ as $L\to \infty$ \cite{Aggarwal:2025hji}. This corresponds to taking the BTZ mass to zero, keeping its angular momentum fixed. Their flat geometry gives rise to the O-plane orbifold first studied in \cite{Cornalba:2005je}. Given the cut-off relation \eqref{cut-btz}, we infer 
\be
\alpha_++\alpha_-=\log\frac{r_++r_-}{r_+-r_-}-\frac{2\epsilon_u}{L\epsilon_\theta}+O(L^{-2})\,.
\ee
Plugging this into \eqref{length-btz} gives
\be
\lim_{L\to\infty}L_{{P}_+^{(\alpha_+)}{P}_-^{(\alpha_-)}}=\frac{2u_0}{\theta_0}+\frac{J}{3}\,\theta_0^2 -\frac{2\epsilon_u}{\epsilon_\theta}\,.
\ee
where we used $J=-2\hat r_+\hat r_-$. This is consistent with taking the $M\to0$ limit of \eqref{HEE:fsc} with $J=-2\hat r_+\hat r_-$ fixed.

\section{Physical interpretation}
\label{sec:microscopic}

This section provides a microscopic interpretation for the geometric statements presented in the last section. We propose to interpret the second vector field leaving the causal diamond invariant as the geometric bulk counterpart of the quantum modular Hamiltonian in the same subregion for a different quantum state, the flipped quantum state obtained by replacing the standard highest-weight representation in the right moving sector of the 2d CFT with a lowest-weight representation, while keeping the same highest-weight representation in the left sector.  We shall refer to this modular Hamiltonian as the \textit{flipped modular} Hamiltonian\footnote{The same geometric generator is called the modular momentum in \cite{Czech:2017zfq,Das:2019iit,Wen:2024yny}, because it generates spatial translations in Rindler coordinates. We use “flipped modular Hamiltonian” for the proposed state-dependent interpretation tested below.}.

We shall prove that 2-pt functions of specific spinning operators computed in the relevant flipped vacua match the bulk bench lengths computed in section \ref{sec:AdS-swing}. Since characters of the flipped representations reproduce the highest-weight characters of BMS$_3$  \cite{Aggarwal:2025hji}, our proposal explains why our bulk and boundary answers match their corresponding flat limits. Furthermore, our cut-off interpretation for the $\alpha_\pm$ light sheaf parameters provides an AdS$_3$ origin for the flat ambiguity pointed out in \cite{Godet:2019wje}.

\subsection{Flipped representation and correlators}

We define a \textit{flipped} representation of the 2d CFT as one whose left moving sector remains in a highest-weight representation, whereas its right moving sector is in a lowest-weight representation. Let us denote the latter by $V_{\textrm{\tiny LW}}(\bar{c},\bar{h})$. This is built upon a lowest-weight state $|\bar{h}\rangle_{\textrm{\tiny LW}}$
\begin{equation}
\bar{L}_0 |\bar{h}\rangle_{\textrm{\tiny LW}} = \bar{h}|\bar{h}\rangle_{\textrm{\tiny LW}}\qquad\qquad
\bar{L}_n |\bar{h}\rangle_{\textrm{\tiny LW}} = 0 \quad \text{for all } n < 0
\label{eq:LWrep}
\end{equation}
annihilated by all lowering operators $\bar{L}_n$ with $n<0$. Descendants of lowest-weight states are created by applying raising operators $\bar{L}_n$ with $n>0$. A state at level $N$ is of the form $\bar{L}_{n_1} \dots \bar{L}_{n_k} |\bar{h}\rangle_{\textrm{\tiny LW}}$, where $n_1 + \dots + n_k = N$. Using the commutation relation $[\bar{L}_0, \bar{L}_n] = -n\bar{L}_n$, the $\bar{L}_0$ eigenvalue of such a state is $\bar{h}-N$. Therefore, the spectrum of $\bar{L}_0$ is bounded from above: $\{\bar{h}, \bar{h}-1, \bar{h}-2, \dots\}$.

As discussed in appendix B of \cite{Aggarwal:2025hji}, characters $\bar \chi_{\bar c,\bar h}^{\textrm{\tiny LW}}(\bar \tau)$ in the lowest-weight representation are related to characters in the highest-weight representation
\begin{equation}
  \bar \chi_{\bar c,\bar h}^{\textrm{\tiny LW}}(\bar \tau) =\text{Tr}_{V_{\textrm{\tiny LW}}(\bar c,\bar h)} \bar q^{\bar L_0 - \bar c/24}= \text{Tr}_{V_{\textrm{\tiny LW}}(\bar c,\bar h)} e^{-2\pi i \bar \tau(\bar L_0 - \bar c/24)}=\chi_{-\bar c,-\bar h}^{\textrm{\tiny HW}}(\bar \tau) = \bar \chi_{-\bar c,-\bar h}^{\textrm{\tiny HW}}(-\bar \tau)  
\label{eq:chi-map}
\end{equation}
This transformation is compatible with the existence of the automorphism between Virasoro algebras
\begin{equation}
  \bar{L}_n \to \bar{L}_n^\prime = -\bar{L}_{-n}\,, \qquad \bar{c} \to \bar{c}^\prime = -\bar{c}\,.
\label{eq:automorphism}
\end{equation}
This map sends a lowest-weight representation with CFT data $(\bar{c},\bar{h})$ to a highest-weight representation with $(\bar{c}^\prime,\bar{h}^\prime)=-(\bar{c},\bar{h})$. 

In the flipped state–operator correspondence of Appendix \ref{app:flipped-correlator}, the flipped primary state created by an operator of weights $(h,\bar h)$ has $\bar L_0$ eigenvalue $\bar h'=-\bar h$. Since CFT 2pt functions are fixed by symmetry, this map determines the 2pt function in the \textit{flipped vacuum}
\begin{equation}
  \langle O_{h,\bar{h}}(z_1,\bar{z}_1)\,O_{h,\bar{h}}(z_2,\bar{z}_2)\rangle_\mt{F} = \langle O_{h,-\bar{h}}(z_1,\bar{z}_1)\,O_{h,-\bar{h}}(z_2,\bar{z}_2)\rangle_\mt{HW} = C_{\mt{F}}\frac{(\bar{z}_1-\bar{z}_2)^{2\bar{h}}}{(z_1-z_2)^{2h}}
\label{eq:2pt-map}
\end{equation}
Notice the eigenvalues of $L_0$ and $\bar{L}^\prime_0$ were replaced by $(h,\,\bar{h}^\prime = -\bar{h})$, the parameters determining the finite conformal scaling transformation law of a quasi-primary operator, in the last equality. This identification always holds for highest-weight representations. However, this is not the case for lowest-weight ones. We shall elaborate further on this point in the next section.

If quantum correlations in the flipped vacuum capture the bulk bench lengths $L_{P^{(\alpha)}_+P^{(\alpha)}_-}$ computed in section \ref{sec:AdS-swing}, one would expect an equality of the form
\begin{equation}
  e^{-mL_{P_+P_-}} = \tilde{\mathcal{N}}\,  \langle O_{h,\bar{h}}(z_1,\bar{z}_1)\,O_{h,\bar{h}}(z_2,\bar{z}_2)\rangle_{\mt{F}} 
\label{eq:matching}
\end{equation}
for some cut-off dependent quantity $\tilde{\mathcal{N}}$ and a "mass" parameter $m$ related to the conformal dimensions $(h,\,\bar{h})$. This is in fact how our bulk bench lengths \eqref{eq:global-bench-sheaf} and \eqref{eq:BTZ-bench-leaf} look.

Let us be more explicit. Given a primary operator $O_{h,\bar{h}^\prime}$ with conformal dimension $(h,\bar{h}^\prime)$ with respect to $L_0$ and $\bar{L}^\prime_0$, its 2-pt function on the cylinder for the highest-weight vacuum equals
\be\label{cor:HW}
\langle O_{h,\bar{h}^\prime}(\theta_1,u_1)O_{h,\bar{h}^\prime}(\theta_2,u_2)\rangle_{\mt{HW}}=\frac{1}{(\sin\frac{\theta_{12}+u_{12}/L}{2})^{2h}(\sin\frac{\theta_{12}-u_{12}/L}{2})^{2\bar{h}^\prime}}\,.
\ee  
Using \eqref{eq:2pt-map} and inserting the operators at the endpoints $\p\mathcal{A}$ of the boundary interval $\mathcal{A}$ gives
\begin{equation}
  \langle O_{h,\bar h}(\theta_0,u_0)O_{h,\bar h}(-\theta_0,-u_0)\rangle_{\mt{F}} = \frac{(\sin(\theta_{0}-u_{0}/L))^{2\bar h}}{(\sin(\theta_{0}+u_{0}/L))^{2h}}
\label{cor:F}
\end{equation}
where we crucially used $\bar{h}=-\bar{h}^\prime$. Comparing with \eqref{eq:global-bench-sheaf}, we conclude there is a precise matching for $h=\bar{h}=-\bar{h}^\prime$, $m\,L=2h$ and $\tilde{\mathcal{N}}=\mathcal{N}^{2h}$.

From the perspective of the CFT defined on the highest-weight vacuum, this corresponds to an operator with vanishing conformal dimension $\Delta = h+\bar{h}^\prime = 0$ and non-zero spin $s=h-\bar{h}^\prime =2h$. This reflects the highly non-local nature of the automorphism \eqref{eq:automorphism}, which can be seen as exchanging the roles of space and time in the Lorentzian theory. 

There is an analogous discussion for the 2d CFT on the plane whose 2-pt function satisfies
\be\ba
{}&\langle O_{h,\bar h}(U_1,V_1)O_{h,\bar h}(U_2,V_2)\rangle_{\mt{F}}^{\text{plane}}=\langle O_{h,-\bar h}( U_1, V_1)O_{h,-\bar h}( U_2, V_2)\rangle_{\mt{HW}}^{\text{plane}}=\frac{V_{12}^{2\bar h}}{U_{12}^{2h}}\,.
\ea\ee
Thus, in both cases the 2-pt function in the flipped vacuum can be related to the length of the bulk bench as 
\be\label{geo-correl}
e^{-mL_{P_+P_-}}=\tilde{\mathcal{N}}\langle O_{h,h}(x_1)O_{h,h}(x_2)\rangle_{\mt{F}}
\ee
with $h=\frac{mL}{2}$ and $ x_{1,2}$ being the two endpoints of $\mathcal{A}$. 
$\tilde{\mathcal{N}}=\left(\frac{\epsilon_U}{\epsilon_V}\right)^{2h}$ is the normalization constant. 

\paragraph{Finite temperature.} Our map \eqref{eq:chi-map} extends our analysis to finite temperature. Indeed, it follows the modular parameters transform as $\tau^\prime = \tau$ and $\bar{\tau}^\prime = -\bar{\tau}$. In terms of the 2d CFT chiral temperatures \eqref{eq:chiralT}, this is equivalent to $\beta^\prime_\pm = \pm \beta_\pm$. Notice this is again compatible with the non-local nature of the automorphism \eqref{eq:automorphism}. Since $x_\pm=\theta\pm \frac{u}{L}$ on the thermal circle satisfy 
$(x_+,x_-)\sim(x_++i\beta_+,x_--i\beta_-)$, the transformation exchanges the roles of space and time. Hence, starting from the standard thermal 2-pt function 
\be
  \langle O_{h,\bar{h}^\prime}(\theta_1,u_1)O_{h,\bar{h}^\prime}(\theta_2,u_2)\rangle_{\mt{HW}}^{\beta_+,\beta_-}=\left(\frac{\beta_+}{\pi}\sinh\frac{\pi}{\beta_+} x_+\right)^{-2h}\left(\frac{\beta_-}{\pi}\sinh\frac{\pi}{\beta_-} x_-\right)^{-2\bar{h}^\prime}\,
\ee
using \eqref{eq:2pt-map} and inserting the operators at the endpoints $\p\mathcal{A}$ of the boundary interval $\mathcal{A}$, we find that the thermal flipped 2-pt function equals
\be\ba
\langle O_{h,\bar{h}}(\theta_0,u_0)O_{h,\bar{h}}(-\theta_0,-u_0)\rangle_{\mt{F}}^{\beta_+,\beta_-} &=\langle O_{h,-\bar h}(\theta_0, u_0)O_{h,-\bar h}(-\theta_0,-u_0)\rangle_{\mt{HW}}^{\beta^\prime_+,\beta^\prime_-} \\
&=\left(\frac{\beta_+}{\pi}\sinh\frac{2\pi}{\beta_+}(\theta_0+u_0/L)\right)^{-2h}\left(\frac{\beta_-}{\pi}\sinh\frac{2\pi}{\beta_-}(\theta_0-u_0/L)\right)^{2\bar h}\,.
\ea
\ee
Comparing with \eqref{eq:BTZ-bench-leaf}, we find the same agreement as in \eqref{geo-correl}.

To sum up, in all examples discussed in this work, we can reproduce the gauge invariant bench lengths computed in section 3 in terms of 2-pt functions of specific boundary operators inserted at the endpoints $\p\mathcal{A}$ of the boundary interval $\mathcal{A}$. Given the swing proposal \eqref{eq:Rindler-prop} conjectured in \cite{Apolo:2020bld}, it may be natural to identify the bench lengths divided by $4G_{\mt{N}}$ as the entanglement entropy of the flipped vacuum. In the next section, we prove this expectation holds for a 2d massless free fermion theory.

\subsection{Bench length as inner horizon entropy}
\label{sec:inner-horizon}

A generic feature of all AdS swing surfaces considered in this work is their ability to probe bulk physics beyond the RT surface. This is made more explicit in the BTZ background given the existence of the outer and the inner horizons. In this section, we use known results in the literature \cite{Wen:2024yny} to stress this feature further. 

Consider the Poincar\'e AdS$_3$ metric
\be
ds^2=\frac{L^2}{4Z^2} dZ^2 +\frac{1}{Z} dUdV\,.
\ee
Any boundary conformal transformation $U=f(u),V=\bar f(v)$ can be extended to the bulk via the following coordinate transformation \cite{Roberts:2012aq}
\be
\ba\label{CT}
U&=f-\frac{2L^2zf'^2\bar f''}{4f'\bar f'+L^2zf''\bar f''},\quad V=\bar f-\frac{2L^2z\bar f'^2f''}{4f'\bar f'+L^2zf''\bar f''},\quad Z=z\frac{16f'^3\bar f'^3}{(4f'\bar f'+L^2zf''\bar f'')^2}.
\ea
\ee
In particular, given the boundary interval $\p\mathcal{A}=\{(U_1,V_1),(U_2,V_2)\}$, the boundary Rindler transformation
\be\label{Rindler}
U=\frac{U_1+U_2}{2}+\frac{U_2-U_1}{2}\tanh\frac{\pi u}{b_1},\quad V=\frac{V_1+V_2}{2}+\frac{V_2-V_1}{2}\tanh\frac{\pi v}{b_2}\,,
\ee
maps this to $\{(-\infty,-\infty), (\infty,\infty)\}$. Using its bulk extension \eqref{CT}, the resulting metric
\be
ds^2=\frac{L^2}{4z^2} dz^2 +\frac{1}{z}(du+\frac{\pi^2L^2z}{b_2^2}dv)(dv+\frac{\pi^2L^2z}{b_1^2}du),
\ee
involves outer and inner horizons $z_\pm = \pm \frac{b_1b_2}{\pi^2L^2}$. We shall show the associated bench matches the bifurcation surface on the \textit{inner} horizon $z_-$.

There are two boundary vector fields preserving the interval. Their bulk extensions after the Rindler transformation are
\be
\xi_+=-b_1\p_u+b_2\p_v,\quad \xi_-=-b_1\p_u-b_2\p_v.
\ee
The Killing horizons of $\xi_\pm $ are $z_\pm=\pm \frac{b_1b_2}{\pi^2L^2}$, i.e. they match the outer and inner bulk horizons. Since the induced metric on each horizon is 
\be
ds^2\big|_{z=\pm\frac{b_1b_2}{\pi^2L^2}}=\frac{\pi^2L^2(b_2du\pm b_1dv)^2}{b_1^2b_2^2}\,,
\ee
the outer and inner horizon entropies satisfy
\be\label{Spm}
S_{\pm}=\frac{\pi L|(b_2\Delta u\pm b_1\Delta v)|}{4G_{\mt N}b_1b_2},
\ee
where $\Delta u,\Delta v$ are the extensions of the $u$ and $v$ coordinates. Following the method in \cite{Jiang:2017ecm} for flat holography, $\Delta u,\Delta v$ can be determined by requiring $U\in(U_1+\epsilon_{\mt{U}},U_2-\epsilon_{\mt{U}}),V\in(V_1+\epsilon_{\mt{V}},V_2-\epsilon_{\mt{V}})$ in the coordinate transformation \eqref{Rindler}. As a result, we find
\be\label{Deltauv}
\Delta u=\frac{b_1}{\pi}\log\frac{U_{21}}{\epsilon_{\mt{U}}},\quad \Delta v=\frac{b_2}{\pi}\log\frac{V_{21}}{\epsilon_{\mt{V}}}.
\ee
Plugging \eqref{Deltauv} into \eqref{Spm}, we find
\be
S_+=\frac{L}{4G_{\mt N}}\log\frac{U_{12}V_{12}}{\epsilon_{\mt{U}}\epsilon_{\mt{V}}}\,,\quad S_-=\frac{L}{4G_{\mt N}}\log\frac{U_{12}\epsilon_{\mt{V}}}{V_{12}\epsilon_{\mt{U}}}\,.
\ee
Note that $S_-$ matches \eqref{length} divided by $4G_{\mt N}$ using \eqref{alpha:Poincare}.
Thus, the relative sign flip between the two chiral sectors
of the modular flow amounts to replacing the outer horizon
generator by the inner horizon generator in the Rindler geometry. Here, we have used the generalization
of the CHM transformation \cite{Casini:2011kv} to nonzero angular
velocity to identify the bench with a regulated segment
of the inner horizon bifurcation surface. This observation was also recently discussed in \cite{Caminiti:2026pma} to stress how swing surfaces can probe deep bulk physics within the AdS/CFT correspondence.

\section{2d CFT free fermion}
\label{sec:fermion}

In section \ref{sec:AdS-swing}, we showed the bulk bench length of certain AdS$_3$ swing surfaces can be reproduced by the 2pt function in the flipped vacuum. Remember the ordinary flow $\xi_+$ differs by a sign from the flipped flow $\xi^\prime=\xi_-$. This flip of sign is reminiscent of the automorphism \eqref{eq:automorphism} and suggests the actual \textit{flipped modular Hamiltonian} satisfies
\begin{equation}
  K_\textrm{F} = K_\textrm{L} - K_\textrm{R}
\end{equation}
when the regular modular Hamiltonian equals $K = K_\textrm{L} + K_\textrm{R}$. To provide evidence supporting this expectation, we study the massless free fermion in 2d. This will also allow us to be more explicit in some of the general features regarding lowest-weight representations mentioned earlier.

Consider the action of a two dimensional massless  fermion theory 
\be
S=\frac{1}{4\pi}\int dzd\bar z(\psi\bar\p\psi+\bar\psi\p\bar\psi)\,.
\label{eq:massless-fermion}
\ee
In the following, we only discuss its right moving chiral sector $(\bar\psi)$ in the NS sector. Its Laurent expansion at the origin 
\be
\bar\psi(\bar z)=\sum_{r\in\mathbb Z+\frac{1}{2}}\bar\psi_r\bar z^{-r-\frac{1}{2}}\,,
\ee
introduces the modes $\bar\psi_r$ satisfying the equal-time anti-commutation relations
\be
\{\bar\psi_r,\bar\psi_s\}=\delta_{r+s,0}\,,\quad \bar\psi^\dagger_r=\bar\psi_{-r}\,.
\ee
For either representation R$\in\{$HW, F$\}$, the right-moving stress tensor and its modes are
\be
\bar T_{\mt R}(\bar z)=-\frac{1}{2}:\bar\psi\bar\p\bar\psi:_{\mt R}=\sum_{n}\bar z^{-n-2}\bar L_n^{\mt R}\,,\quad \bar L_n^{\mt R}=\frac{1}{2}\sum_{r\in\mathbb Z+\frac{1}{2}}\left(\frac{n}{2}-r\right):\bar\psi_r\bar\psi_{n-r}:_{\mt R}
\ee
where the subindex HW refers to the highest-weight vacuum, whereas F refers to the flipped vacuum.
The colon denotes the normal ordering where annihilators for that polarization are moved to the right. While quantization in the highest-weight vacuum requires
\be
\bar\psi_{r>0}|0\rangle_\mt{HW}=0\,,
\ee
quantization in the flipped vacuum chooses the opposite polarization
\be
\bar\psi_{r<0}|0\rangle_\mt{F}=0\,.
\ee
This matches the definition of a lowest-weight representation in \eqref{eq:LWrep}, but will change its normal ordering. It can be shown that
\be
\bar L_{n\leq1}^\mt{F}|0\rangle_\mt{F}=0\,.
\ee
Furthermore, $\bar L_n^\mt{F}$ satisfies the Virasoro algebra with $\bar c_\mt{F}=-\frac{1}{2}$. The sign and normalization follow directly from
\be
\bar L_2^{\mt{F}}|0\rangle_{\mt{F}}=\frac{1}{2}\bar\psi_{\frac{1}{2}}\bar\psi_{\frac{3}{2}}|0\rangle_{\mt{F}}\,,\quad ||\bar L_2^{\mt F}|0\rangle_{\mt F}||^2=\frac{1}{4}=-\frac{\bar c_{\mt{F}}}{2}\,.
\ee
Define the Lorentzian correlation function of $\bar\psi$ as $D_{\mt R}(\bar z_1,\bar z_2)=\langle\bar\psi(\bar z_1)\bar\psi(\bar z_2)\rangle_{\mt R}$. The two polarizations occupy opposite frequency half-lines, and therefore, we have
\be
\begin{aligned}
D_{\mt {HW}}(\bar z_1,\bar z_2)&=\int_0^\infty dke^{-ik(\bar z_1-\bar z_2)}=\frac{-i}{\bar z_1-\bar z_2-i\epsilon}\,, \\
D_{\mt {F}}(\bar z_1,\bar z_2) &=\int_{-\infty}^0 dke^{-ik(\bar z_1-\bar z_2)}=\frac{i}{\bar z_1-\bar z_2+i\epsilon}\,.
\end{aligned}
\label{eq:2pt}
\ee
The opposite frequency occupancy is what reverses the $i\epsilon$ prescription. 

The 2-pt function \eqref{eq:2pt} provides an explicit example of the general argument given in section \ref{sec:microscopic}. The massless free fermion defined in \eqref{eq:massless-fermion} transforms as
\be
\bar\psi^\prime(\bar z^\prime)=\left(\frac{d\bar f}{d\bar{z}}\right)^{-1/2}\bar\psi(\bar z)\,.
\ee
This fixes the scaling of the 2-pt function, in agreement with \eqref{eq:2pt}. However, the primary state created by $\bar\psi$ acting on the flipped vacuum has the opposite eigenvalue
 $-\frac{1}{2}$ of $\bar L_0^\mt{F}$. Let us make this point more explicit. In contrast with the usual highest-weight state, which is created at $\bar z=0$, the
lowest-weight state is created at the opposite radial end, i.e.
\be
|\bar\psi\rangle_\mt{F}=\lim_{\bar z\to\infty}\bar z^{2\bar h}\bar\psi(\bar z)|0\rangle_\mt{F}=\bar\psi_{\frac{1}{2}}|0\rangle_\mt{F}\,.
\ee
Moreover, it can be checked that
\be
[\bar L_m^\mt{F},\bar\psi_r]=-\left(r+\frac{m}{2}\right)\bar\psi_{m+r}\,.
\ee
Then it is easy to see
\be
\bar L_{m<0}^\mt{F}|\bar\psi\rangle_\mt{F}=0\,,\quad \bar L_0^\mt{F}|\bar\psi\rangle_\mt{F}=-\frac{1}{2}|\bar\psi\rangle_\mt{F}\,.
\ee
This confirms that the  $\bar L_0^\mt{F}$ eigenvalue is minus the scaling weight $\bar{h}=\frac{1}{2}$.


Let us return to the discussion of the flipped modular Hamiltonian. The literature establishes a sharp relation between the modular Hamiltonian of a chiral free fermion on an interval $A$ and its 2-pt function $D_{\mt R}$ \cite{Chung:2001zz,henley2002closed,Peschel:2002yqj,Eisler:2009vye,Arias:2018tmw}
\begin{equation}
  K_\mt{R} =\frac{1}{2} \int_\text{A} \frac{dx}{2\pi}\,\frac{dy}{2\pi}\,\bar{\psi}^\dagger(x)\,H_\mt{R}(x,y)\,\bar{\psi}(y)\,,
\end{equation}
where the kernel $H_\mt{R}(x,y)$ is related to the 2-pt function by\footnote{According to our convention, we normalize the real field and integral kernels by
\be
\{\bar\psi(x),\bar\psi(y)\}=2\pi\delta(x-y)\,,\quad (Af)(x)=\int_A\frac{dy}{2\pi}A(x,y)f(y)\,.
\ee
Thus, the identity kernel is $\mathbf 1(x,y)=2\pi\delta(x-y)$. 
}
\be\label{HS-D}
H_\mt{R}=-\log\frac{\mathbf 1-D_{\mt R}}{D_{\mt R}}\,.
\ee
Using the Sokhotski–Plemelj theorem
$$\lim_{\epsilon \to 0^+} \frac{1}{x \pm i\epsilon} = \mathcal{P}\left(\frac{1}{x}\right) \mp i\pi \delta(x)$$ 
where $\mathcal{P}$ denotes the Cauchy principal value, we can expand both 2-pt functions in \eqref{eq:2pt} as
\begin{equation}
\begin{aligned}
  D_\mt{HW} &= -i \left[ \mathcal{P}\left(\frac{1}{x}\right) + i\pi \delta(x) \right] = -i \mathcal{P}\left(\frac{1}{x}\right) + \pi \delta(x)\,, \\
  D_\mt{F} &= i \left[ \mathcal{P}\left(\frac{1}{x}\right) - i\pi \delta(x) \right] = i \mathcal{P}\left(\frac{1}{x}\right) + \pi \delta(x)\,,
\end{aligned}
\end{equation}
 When adding both distributions, the principal value parts cancel, leading to
$$D_\mt{HW} + D_\mt{F} = 2\pi \delta(x) = 2\pi \delta(\bar z_1 - \bar z_2)\,.$$ 
This suggests that $D_\mt{F}=\mathbf 1- D_\mt{HW}$.
These mathematical considerations allow us to conclude
\be
H_\mt{F}=-H_\mt{HW} \qquad \Rightarrow \quad K_\textrm{R}^{\mt F} =-K_{\textrm{R}}^{\mt{HW}}\,.
\label{eq:modF-H}
\ee
This proves our expectation for the massless free fermion theory \eqref{eq:massless-fermion}. 

\paragraph{Entanglement entropy in the flipped vacuum.} The entanglement entropy for a massless free fermion on an interval satisfies \cite{Casini:2007bt,Casini:2009vk}
\begin{equation}
  S=-\frac{1}{2}\text{Tr}[D\log D+(\mathbf 1-D)\log(\mathbf 1-D)]\,.
\end{equation}  
Given \eqref{HS-D} and \eqref{eq:modF-H}, it follows that the entanglement entropy in the flipped vacuum $(S_\mt{F})$ equals the entanglement entropy in the highest-weight vacuum $(S_\mt{HW})$. Since $S_\mt{HW}$ obeys the 2d CFT universal formula (including both chiral sectors) \cite{Calabrese:2004eu}
\be
S_{(c,\bar c)}^\mt{HW}=\frac{c}{6}\log\frac{z_{12}}{\epsilon}+\frac{\bar c}{6}\log\frac{\bar z_{12}}{\epsilon}\,,
\ee
this allows us to write the flipped entanglement entropy as
\be
S_\mt{F}=S^\mt{F}_{(1/2,-1/2)}=S^\mt{HW}_{(1/2,1/2)}\,.
\ee
In light of the more general results discussed in earlier sections, one may wonder whether $S^\mt{F}_{(c,\bar \bar c^{\mt{F}})}=S^\mt{HW}_{(c,-\bar c^{\mt{F}})}$ holds universally for the entanglement entropy in a 2d CFT flipped vacuum.


To sum up, the opposite right-moving polarization yields a lowest-weight Virasoro module with $c_{\mt F}=-\frac{1}{2}$, reverses the right-moving interval modular flow, and leaves the entanglement entropy invariant. This gives a concrete realization of the sign flip proposed in section~\ref{sec:microscopic}.

\paragraph{Closing remark.} The massless free fermion discussed above gives rise to the BMS$_3$ central charges $c_\mt{L}=1$ and $c_\mt{M}=0$ after taking its ultrarelativistic limit. Thus, the type of parent 2d CFT leading to $c_\mt{L}=0$ and $c_\mt{M}\neq0$, as required for 3d flat holography must be different, as stressed in section 7 of \cite{Aggarwal:2025hji}. Nevertheless, the free massless fermion theory confirms the flip of sign in the modular Hamiltonian (see \eqref{eq:modF-H}) and provides a formula to compute the entanglement entropy in the flipped vacuum from the known one in the highest-weight vacuum by flipping the sign of the right moving central charge.

\section{Analytical continuation}
\label{sec:timelike}

Timelike entanglement entropy has attracted growing interest in recent years. In \cite{Doi:2023zaf}, it is defined by analytically continuing the ordinary entanglement entropy to a timelike subsystem. Its holographic dual is an extremal curve composed of both spacelike and timelike segments,  with a specified complex-length prescription \cite{Doi:2023zaf,Heller:2024whi}.  
In this section, we explore an analogous analytic continuation of the AdS$_3$ swing surface configuration.

\subsection{Clarification on configurations}

Remember that given a boundary causal diamond, there exist two boundary conformal Killing vectors preserving it :$\zeta$ and $\zeta'$. While
integral curves of $\zeta$ are timelike inside the diamond, those of $\zeta'$ are spacelike,as illustrated in figure \ref{fig:flow}.
\begin{figure}
    \centering
    \includegraphics[width=0.4\linewidth]{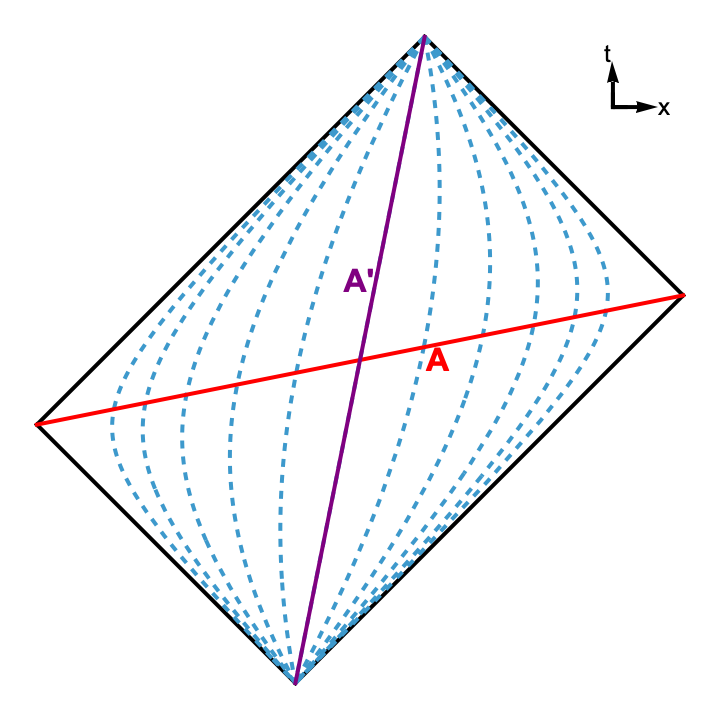}
        \includegraphics[width=0.4\linewidth]{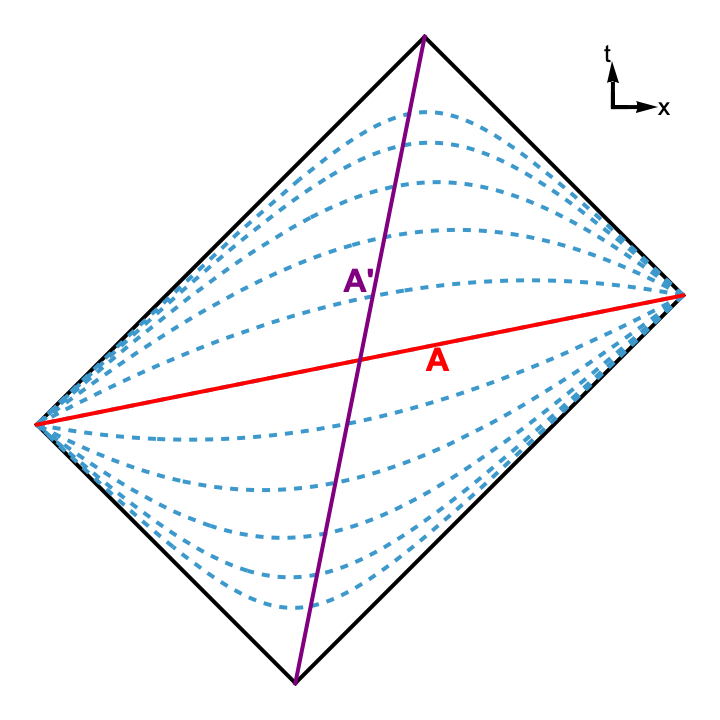}
    \caption{The modular flow (dashed lines) generated by $\zeta$(left) and $\zeta'$ (right). $A$ (red) denotes the spacelike interval bounded by the left and right corners of the causal diamond and $A'$ (purple) denotes the timelike interval bounded by the upper and lower tips.}
    \label{fig:flow}
\end{figure}
 $\zeta$ and $\zeta'$ can be uniquely extended into bulk isometry generators: $\xi$ and $\xi'$, respectively. The fixed points $\gamma_\xi$  of $\xi$, intersect the boundary at the left and right corners of the causal diamond, while $\gamma_{\xi'}$, the fixed-point set of $\xi'$, does so at the lower and upper tips of the causal diamond. Furthermore, $\gamma_{\xi'}$ consists of two disconnected branches, as illustrated in figure \ref{fig:fixpoints}. 
\begin{figure}
    \centering
    \includegraphics[width=0.4\linewidth]{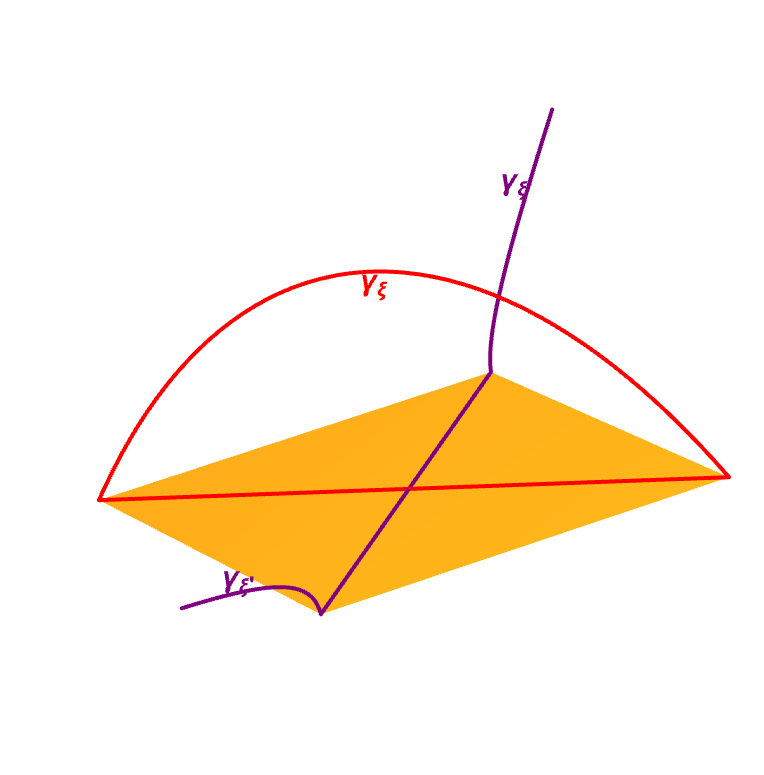}
    \caption{Fixed points  $\gamma_\xi$(red) and $\gamma_{\xi'}$(purple) in the bulk.}
    \label{fig:fixpoints}
\end{figure}

Given either $\gamma_\xi$ or $\gamma_{\xi'}$, one can construct a curve homologous to $\mathcal{A}$ or $\mathcal{A}'$. There are four possible configurations. Two of them are \textit{RT}-related: the $\xi$ flow together with the spacelike interval $\mathcal{A}$ and the $\xi^\prime$ flow together with the timelike interval $\mathcal{A}^\prime$. The remaining two require null ropes and are \textit{swing surface}-related: either the $\xi^\prime$ flow together with a spacelike interval $\mathcal{A}$ (as studied in the main body of this work), or the $\xi$ flow with a timelike interval $\mathcal{A}^\prime$. These configurations are summarized in table \ref{table} and their geometry is illustrated in figure \ref{fig:config}. 

\begin{table}[h]
\centering
\begin{tabular}{|c|p{4cm}|p{4cm}|}
\hline
&$\gamma_\xi$ & $\gamma_{\xi'}$ \\ \hline
Spacelike interval $\mathcal{A}$ &(i) $\gamma_\xi\sim\mathcal{A}$ $\Rightarrow$ Entanglement entropy  & (ii) $\gamma_{\mathcal{A}}\cup\gamma_+\cup\gamma_-\sim\mathcal{A}$ $\Rightarrow$ Proposed flipped-state entropy \\ \hline
Timelike interval $\mathcal{A'}$ & (iii) $\gamma_{\mathcal{A}'}\cup\gamma'_+\cup\gamma'_-\sim\mathcal{A'}$ $\Rightarrow $ Not known & (iv) $\gamma_{\xi'}\cup\gamma_t\sim\mathcal{A}'$ $\Rightarrow$ Timelike entanglement entropy \\ \hline
\end{tabular}
\caption{The table summarizes the geometric object and quantity computed from it under different homology conditions. $\sim$ refers to the homology  relation. Cases (i) and (iv) correspond to RT configurations while (ii) and (iii) are swing surface configurations.}
\label{table}
\end{table}

\begin{figure}
    \centering
     \includegraphics[width=0.45\linewidth,height=5cm]{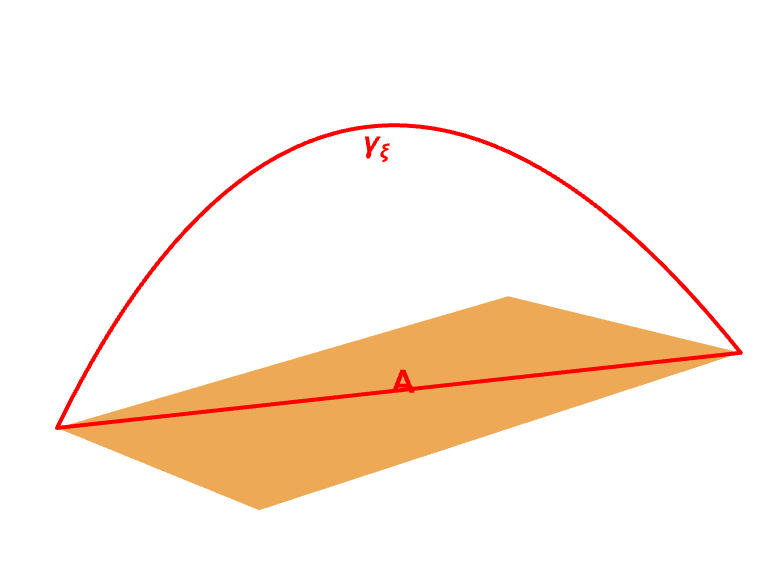}
     \includegraphics[width=0.45\linewidth,height=5cm]{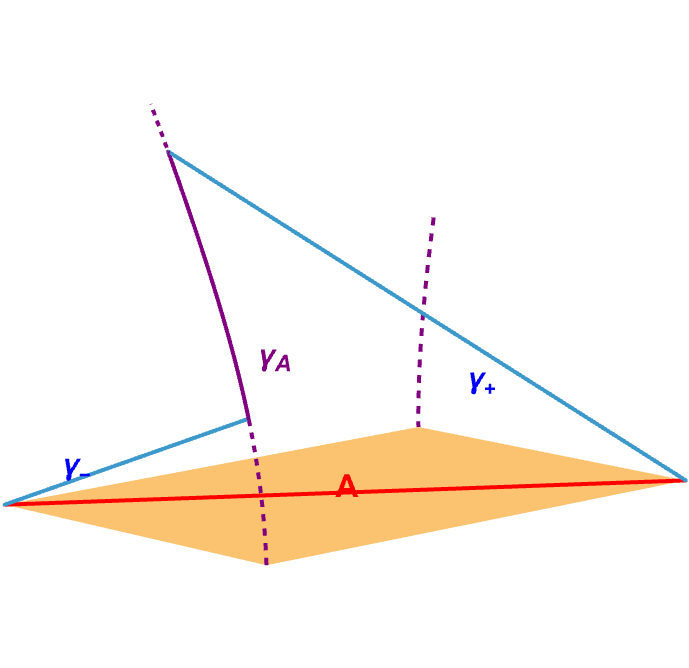}
      \includegraphics[width=0.45\linewidth,height=5cm]{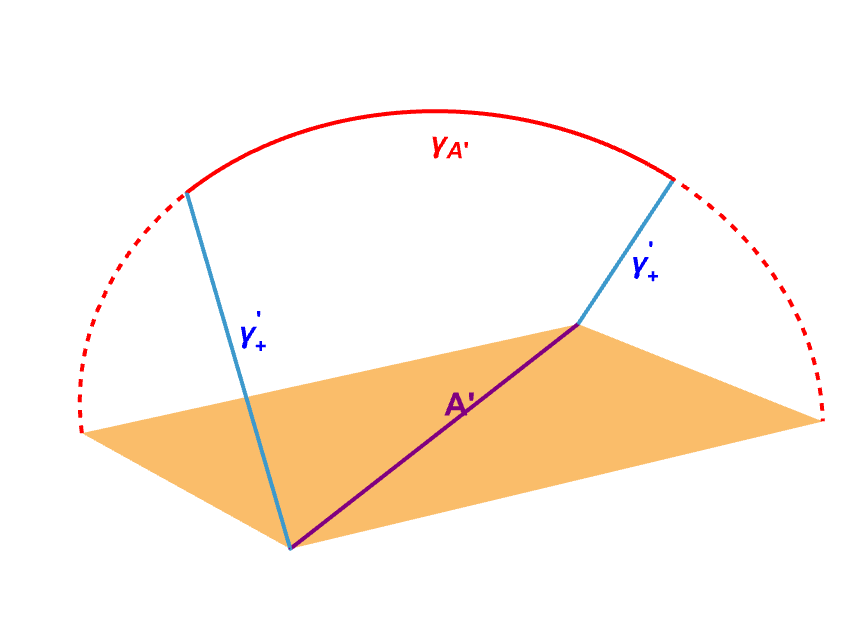}
       \includegraphics[width=0.45\linewidth,height=5cm]{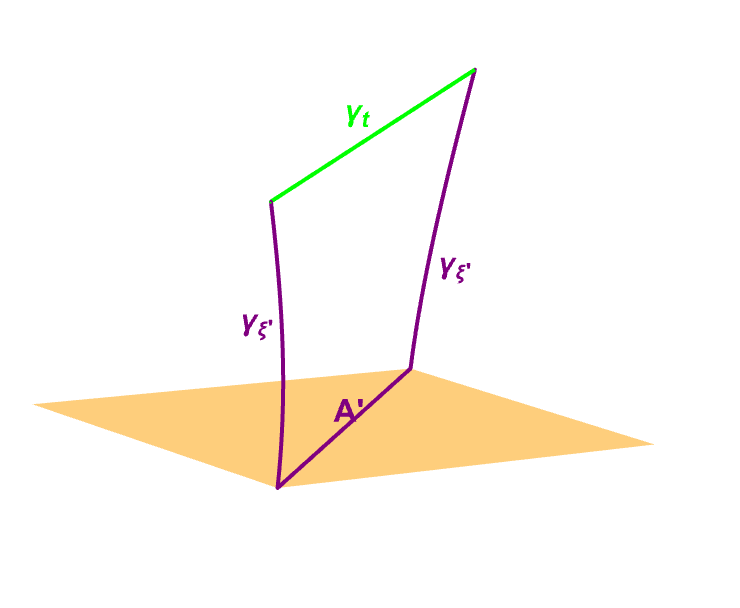}
    \caption{The figure shows the four configurations under different homology conditions which are in correspondence to the four cases listed in table \ref{table}. In cases (ii) and (iii), the blue curves are null ropes and $\gamma_A,\gamma_{A'}$ are segments of $\gamma_{\xi'},\g_{\xi}$ bounded by the ropes. In case (iv), the green line $\gamma_t$ is the timelike geodesic which completes the prescribed configuration and contributes to the imaginary part of the timelike entanglement entropy. Panel (iii) depicts the real-bench configuration and the fixed-$\alpha_i$ continuation (iii’) is illustrated in figure \ref{fig:case3'}.  }
    \label{fig:config}
\end{figure}

\subsection{Swing surface for timelike interval}

The relation between case (i) and case (iv) is studied in \cite{Doi:2023zaf}. 
Consider a \textit{spacelike} interval $\mathcal{A}:(-l_U/2,-l_V/2)\to(l_U/2,l_V/2)$ with entanglement entropy given by
\be\label{EE}
S=\frac{c}{6}\log\frac{l_Ul_V}{\epsilon_U\epsilon_V}\,.
\ee
The timelike entanglement entropy in \cite{Doi:2023zaf} is defined by analytically continuing  \eqref{EE} to timelike intervals $l_Ul_V<0$. This leads to
\be
S^{(T)}=\frac{c}{6}\log\frac{-l_Ul_V}{\epsilon_U\epsilon_V}+\frac{\pi c}{6}i\,.
\label{eq:T1}
\ee
Such an analytically continued CFT answer can be holographically reproduced using the bulk curve in case (iv). The latter corresponds to a \textit{timelike} interval $\mathcal{A}^\prime$, with a homology condition requiring the union of two extremal curves $\gamma_{\xi'}$ and $\gamma_t$, i.e. both being stationary against the variations of the joining points. The timelike entanglement entropy \eqref{eq:T1} is matched by the bulk curve formula 
\be
S^{(T)}=\frac{L_{\gamma_{\xi'}}+i|L_{\gamma_t}|}{4G_{\mt N}}\,.
\ee
For a single timelike interval in vacuum AdS\(_3\), the Rindler construction used earlier reproduces the same two spacelike geodesics and the timelike segment joining them \cite{Wen:2024yny,Shalamzari:2026icf}. The two spacelike branches \(\gamma_{\xi'}\) correspond to the bifurcation curve of the inner Rindler horizon, while the timelike geodesic \(\gamma_t\) runs radially between the two horizons, where the radial direction is timelike. It starts at the inner horizon, reaches the outer horizon at its midpoint and returns to the inner horizon, accumulating a total proper time \(\pi L\) (see Figure~2 in \cite{Shalamzari:2026dgq}).

Given such a relation and the earlier analysis of the swing surfaces in case (ii), it is natural to study their analytic continuation and to explore whether the latter is related to case (iii). This is what we discuss next.

When analytically continuing the endpoint separations in case (ii) to $U_{12}V_{12}<0$, two different situations can arise. One can either keep the light-sheaf parameters $\alpha_i$ fixed (defining case (iii')), or one can change them so that the causality at the cut-off surface $\mathcal{B}_\epsilon$ is preserved (case (iii)). We can understand this choice from our earlier discussions. Consider the Poincar\'e AdS$_3$ set-up for technical simplicity. For the spacelike configuration (ii), Eq.~\eqref{length} requires
\be\label{cond:same-branch}
\frac{U_{12}}{V_{12}}
\frac{(1+\alpha_1)(1+\alpha_2)}
     {(1-\alpha_1)(1-\alpha_2)}>0\,.
\ee
Thus, the light-sheaf factor was positive. Continuing to a timelike interval at \textit{fixed} $\alpha_i$ reverses the sign of this expression, placing the two intersections determining the bench on \textit{different} real components. Technically, this is the origin of the complex entanglement entropy obtained by analytic continuation. As reviewed below, geometrically, there is no real geodesic connecting the two intersection points. This is where complex curves enter this discussion. 

To keep \eqref{cond:same-branch} positive for a \textit{timelike} interval so that the entanglement entropy remains real would require a negative light-sheaf factor and hence a different choice of ropes. This is case (iii). Since we are exploring the swing surface configuration for a timelike interval by analytical continuation, the relevant bulk vector fields and curves retain the same form as the ones studied in section~\ref{sec:poincare}. To have a timelike interval, we choose parameters such that $U_{12}V_{12}<0$. The bifurcating surface $\gamma_{\xi'}$ is now just the ordinary RT surface ending on a spacelike boundary interval. However, to ensure that the ropes intersect the same branch of the bifurcating surface, we must change the range of $\alpha_i$, for example to $|\alpha_1|<1$ and $|\alpha_2|>1$, so that the light-sheaf factor in \eqref{cond:same-branch} is negative. This can be confirmed by explicitly solving for the intersections using \eqref{bifur-Poincare} and \eqref{rope-Poincare}.

\paragraph{Case (iii').} Let us return to case (iii') where the leaf-parameters $\alpha_i$ remain fixed when analytically continuing case (ii) to a timelike interval. The bench length becomes\footnote{Notice $U_{12}$ was used instead of $U_{21}$ in earlier spacelike interval computations.}
\be\label{LppaT}
L_{\gamma_{\mathcal{A}'}}=L\log\frac{U_{21}(1+\alpha_1)(1+\alpha_2)}{V_{12}(1-\alpha_1)(1-\alpha_2)}+L\pi i\,.
\ee
Next, we discuss the generic geometric features outlined earlier in a canonical example.

Without loss of generality, consider $x_2=-x_1>0\,,u_2=-u_1>0$ with $u_2^2>L^2x_2^2$. Furthermore, we also focus on the null ropes that are tangent to $\p_r$, i.e. $\alpha_1=\alpha_2=0$. The dependence on general $\alpha_i$ is retained in \eqref{LppaT}. The intersection points between the ropes and $\gamma_{\xi'}$ are
\be
P_\pm=\Big\{u=\pm u_2\,,\,\,r=\pm\frac{L^2u_2}{u_2^2-L^2x_2^2}\,,\,\,x=\pm x_2\Big\}\,.
\ee
Note that the radial coordinate for $P_-$ is negative, placing it in the continuation of this Bondi chart beyond the Poincar\'e horizon. The problem reduces to finding a geodesic connecting $P_\pm$. Such a geodesic $x^{\mu}(s)$, with $s$ being the affine parameter, satisfies three ODEs for the velocity vector
\be
(\p_u)_\mu\frac{dx^\mu}{ds}=P_u\,,\quad (\p_x)_\mu\frac{dx^\mu}{ds}=P_x\,,\quad \frac{dx^\mu}{ds}\frac{dx_\mu}{ds}=1\,.
\ee
Solving the geodesic equations with a proper choice of integration constants, we get
\be
\ba
u(s)&=Lx_2\coth\frac{s}{L}+\frac{i\sqrt{u_2^2-L^2x_2^2}}{\sinh\frac{s}{L}}\,,\\
r(s)&=-\frac{iL^2\sinh\frac{s}{L}}{\sqrt{u_2^2-L^2x_2^2}}\,,\\
x(s)&=\frac{u_2\coth\frac{s}{L}}{L}\,,
\ea
\ee
where the complex parameter $s$ runs from $\left(-s_*,s_*\right)$ with $s_*=L\left(\tanh^{-1}\frac{Lx_2}{u_2}+\frac{\pi}{2}\,i\right)$. Since these are complex curves, in principle, every contour in the complex $s$ plane with endpoints $\pm s_*$ corresponds to a complex geodesic. Hence, there is an infinite number of these with the same length $2s_*$, since any such curve on the complex $s$-plane would be a geodesic connecting $P_-$ to $P_+$. 

Let us point out the existence of a contour analogous to the one discussed in
\cite{Heller:2024whi}. We split the contour into three segments:
\begin{equation*}
    \begin{aligned}
        \textbf{1}_-: &\,\, \text{from}\,\,-s_*\,\, \text{to}\,\, -L\,\frac{\pi}{2}\,i\,\,\text{at constant}\,\, \text{Im}(s)=-L\,\frac{\pi}{2};\\
        \textbf{2}: &\,\, \text{from}\,\,-L\frac{\pi}{2}\,i\,\, \text{to}\,\, L\,\frac{\pi}{2}\,i\,\,\text{at constant}\,\, \text{Re}(s)=0;\\
        \textbf{1}_+: &\,\, \text{from}\,\,L\frac{\pi}{2}\,i\,\, \text{to}\,\, s_*\,\,\text{at constant}\,\, \text{Im}(s)=L\,\frac{\pi}{2};\\
    \end{aligned}
\end{equation*}
By construction, the segments $\textbf{1}_\pm$ are real and connect $P_\pm$ to $P'_\pm$ with
\be
P'_\pm=\Big\{u=\pm\sqrt{u_2^2-L^2x_2^2}\,,\,\,r=\pm\frac{L^2}{\sqrt{u_2^2-L^2x_2^2}}\,,\,\,x=0\Big\}\,.
\ee
The curve \textbf{2} is timelike and connects $P_-'$ to $P_+'$. Figure \ref{fig:case3'} shows the corresponding contour in the complex $s$ plane.
\begin{figure}
    \centering
    \includegraphics[width=0.8\linewidth]{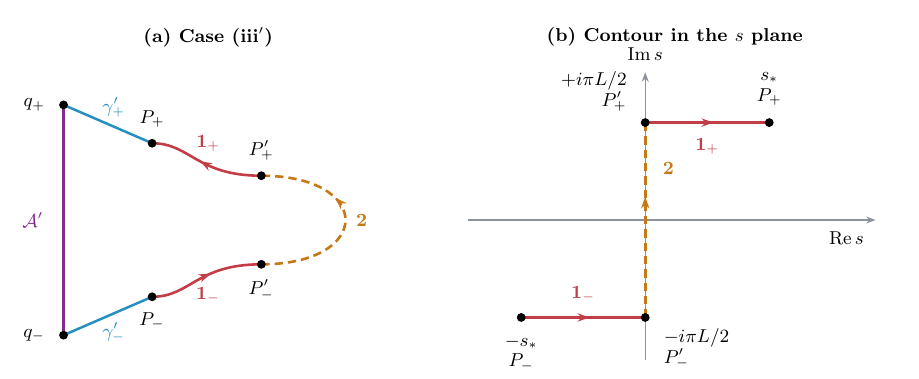}
    \caption{Case (iii') for $\alpha_1=\alpha_2=0$. Left: null ropes run from the endpoints of the timelike boundary interval $\mathcal{A}'$ and are connected by a complex geodesic. Right: the corresponding contour in the complex s plane.}
    \label{fig:case3'}
\end{figure}
 If we use Poincar\'e time $t$ instead of Bondi time $u$ to parametrize this curve, we find
\be
t(s)=-i\,x_2\cot\frac{s}{L}\,,\quad r(s)=\frac{L^2}{\sqrt{u_2^2-L^2x_2^2}}\,\sin\frac{s}{L}\,,\quad x(s)=-i\,\frac{u_2}{L}\,\cot\frac{s}{L}
\ee
with $s\in L[-\frac{\pi}{2},\frac{\pi}{2}]$. Therefore, the coordinates $t,x$ are purely imaginary along the curve. If we further let $t=i\tau,x=i\chi$, the curve \textbf{2} is a real geodesic crossing the Poincar\'e horizon $r=0$ in the Wick-rotated AdS$_3$ with the metric
\be
ds^2=\frac{L^2dr^2}{r^2}+r^2(d\tau^2-d\chi^2)\,.
\ee
The complex curve $\textbf{1}_-\cup\textbf{2}\cup\textbf{1}_+$ as a whole extremizes the length functional $\int ds\sqrt{\frac{dx^\mu}{ds}\frac{dx_\mu}{ds}}$, as in \cite{Heller:2024whi}.

As stressed earlier, we can replace $\textbf{2}$ with any other timelike geodesic $\textbf{2}'$ that exists in the original AdS$_3$ space with the same length. One example is the geodesic $\textbf{2}'$ given by
\be
u(s)=\sqrt{u_2^2-L^2x_2^2}\cot\frac{s}{2L}\,,\quad r(s)=\frac{L^2}{\sqrt{u_2^2-L^2x_2^2}}\sin\frac{s}{L}\,,\quad x(s)=0\,,\quad s\in \frac{\pi}{2}L[-1,1]\,.
\ee
The overall curve $\textbf{1}_-\cup\textbf{2}'\cup\textbf{1}_+$ is analogous to the one considered in \cite{Doi:2023zaf}, even though it is not clear how to derive it from an extremisation principle.

Our analysis suggests that the analytic continuation of the swing surface in case (ii) leading to (iii') shares similar features to the analytic continuation of the spacelike RT surfaces leading to timelike entanglement. In fact, we note that the imaginary part in \eqref{LppaT} has the same functional form as the timelike entropy with $\bar c=-c$ in \cite{Chu:2025sjv} \footnote{More precisely, if we set $c_L=-c_R$ in Eq. (3.7) of \cite{Chu:2025sjv}, the result agrees with the analytic continuation of \eqref{length:btz2} in our black hole computation modulo cutoff-dependent terms.}. Therefore, if we were to interpret the length in \eqref{length} divided by $4G_{\mt N}$ as the entanglement entropy for a CFT with $\bar c=-c$, case (iii') would be the correct analytical continuation matching its timelike entanglement entropy.

 \section{Discussion}
 \label{sec:conclusion}
 
 Given a spacelike interval in a two-dimensional CFT with fixed endpoints, preservation of its causal diamond and imposing the usual imaginary period leave the relative sign of the two chiral flows undetermined. The ordinary modular flow is timelike inside the diamond. Reversing its right-moving contribution gives the spacelike flow generated by the modular momentum~\cite{Czech:2017zfq,Das:2019iit}. While the ordinary flow leads to the extremal RT geodesic anchored at the endpoints of the interval, the flipped flow leads to an AdS swing surface~\cite{Apolo:2020bld,Fareghbal:2020dtq,Wen:2024yny} made of null ropes originating from the same endpoints and a bench segment probing the bulk interior. Our work proposes that the bulk bench length encodes the quantum correlations of the boundary theory in the flipped vacuum. The latter is defined by being in a highest-weight representation in the left-moving sector and a lowest-weight representation in the right-moving sector.

We computed the regulated bench length in global and Poincar\'e AdS\(_3\) and on the covering space of rotating BTZ. We pointed out the null ropes are not unique: their intersections with a radial cutoff surface determine the cutoff ratio entering the length, extending the observation made in flat space in \cite{Godet:2019wje}.  In rotating BTZ the fixed curve extends behind the outer horizon, and at fixed cutoff ratio the bench can move along this curve without changing its length. Scaling the rope parameters with the AdS radius recovers both the flat-space flow and the regulated bench length. For rotating BTZ, one limit yields a flat space cosmology; a second, at vanishing mass and fixed angular momentum, yields the O-plane orbifold. The latter bench length agrees with the zero-mass limit of the former.

On the plane, \(e^{-m\ell_{\rm bench}}\) is proportional to \((\bar z_{12}/z_{12})^{mL}\), with a cutoff-dependent normalization. Here \(L\) is the AdS radius and \(\ell_{\rm bench}\) is the regulated length with the orientation used above. This ratio has the two-point dependence of a spinning primary with transformation weights \((h,-h)\), where \(h=mL/2\). In the flipped state–operator correspondence, the right-moving zero-mode eigenvalue of the state is the negative of the transformation weight of the field. The bench therefore selects an operator whose state has equal eigenvalues of \(L_0\) and \(\bar L_0\). The right-moving Majorana field illustrates the distinction: its transformation weight is \(1/2\), but the state it creates on the flipped vacuum has \(\bar L_0\) eigenvalue \(-1/2\). 

Moreover, the interval Rindler transformation maps the ordinary and flipped fixed curves to the outer and inner bifurcation surfaces of the auxiliary geometry, respectively~\cite{Wen:2024yny}. There is a related observation in flat holography: the cosmological horizon whose entropy is reproduced by the BMS$_3$ Cardy formula descends from the inner horizon of rotating BTZ~\cite{Bagchi:2012xr}. For a finite interval in rotating BTZ, our results raise a more specific question. The bench can lie behind the outer horizon, but its length alone does not determine where on the fixed curve it lies. It would also be interesting to determine whether an analogous observable exists in higher dimensions, where the left--right Virasoro decomposition used here is no longer available. 

The massless Majorana fermion also gives a field-theory realization of the flipped modular flow. Reversing the right-moving polarization replaces the right-moving two-point operator restricted to the interval, $D_{\mt{HW}}$, by $D_{\mt{F}}=\mathbf{1}-D_{\mt{HW}}$. This reverses the sign of the right-moving modular kernel while leaving the left-moving one unchanged. Thus, up to the additive constant that normalizes the reduced density matrix, the interval modular Hamiltonian in this model is
\be
    K_{\rm F}=K_{\mt{L}}-K_{\mt{R}}\,.
\ee
The interval entropy nevertheless agrees with that of the ordinary vacuum as each eigenvalue $d$ of $D_{\mt{HW}}$ contributes the same entropy as $1-d$.

The fermion and the bulk bench suggest a common rule for the universal part of the flipped-vacuum interval entropy. For a spacelike interval on the plane, we conjecture
\be
  S_{(c,\bar c_{\rm F})}^{\rm F} 
    =\frac{c}{6}\log\frac{|z_{12}|}{\epsilon_z}
     -\frac{\bar c_{\rm F}}{6}
      \log\frac{|\bar z_{12}|}{\epsilon_{\bar z}}\,,
\ee
where $\bar c_{\rm F}$ is the right-moving central charge in the flipped representation. For the fermion, $c=1/2$ and $\bar c_{\rm F}=-1/2$, so the two logarithms add and the ordinary entropy is recovered. In the classical Einstein calculation, $\ell_{\rm bench}/(4G_{\mt{N}})$ instead gives their difference, with coefficient $L/(4G_{\mt{N}})$. We propose that this geometric quantity computes the flipped interval entropy in the holographic theory. A direct replica calculation in a flipped theory whose flat limit has $c_{\mt{M}}\neq 0$ would test this identification in the sector relevant to Einstein gravity.

The choice of null ropes also matters when the interval is continued to timelike separation. In Poincar\'e AdS$_3$, continuing the endpoint separations at fixed rope parameters places the two intersections on different real branches of the fixed curve. The continued length acquires an imaginary contribution $i\pi L$ on the branch chosen in Section~\ref{sec:timelike}. For the canonical ropes we exhibited a complex geodesic joining the intersections with precisely this length.

 \paragraph{Acknowledgements.} We would like to thank Wei Song for discussions. JS would like to thank Jacqueline Caminiti, Rob Myers and Sabrina Pasterski for discussions on related matters. JS would like to thank Arjun Bagchi, Daniel Grumiller and St\'ephane Detournay for many discussions over the years on related topics.  JS would like to thank the Perimeter Institute for hospitality during the completion period of this project. JS was supported by the Science and Technology Facilities Council [grant number ST/X000494/1].


 \newpage
 
\appendix

\section{Invariant geometric modular flows}
\label{sec:appA}

The purpose of this appendix is to examine whether a set of geometric conditions uniquely determines the boundary modular flow. Our analysis justifies the existence of the flipped flow discussed in Section~\ref{sec:AdS-swing}.

Given an interval $\mathcal{A}$, we follow reference \cite{Apolo:2020qjm} and require the boundary modular flow generator $\zeta$ to satisfy
\begin{itemize}
\item $\zeta$ is a linear combination of vacuum symmetry generators. In the case of CFT$_2$, $\zeta$ is a linear combination of $\mathfrak{sl}(2,\mathbb R)\oplus \mathfrak{sl}(2,\mathbb R)$ generators.
    \item The endpoints of $\mathcal{A}$ are fixed points of $\zeta$.
    \item The causal diamond $D[\mathcal{A}]$ is invariant under the flow $e^{s\zeta}$ for $s\in\mathbb R$.
    \item The flow has an imaginary periodicity $i$. More precisely, if we define $x(s)=e^{s\zeta}x(0)$, then $x(s+i)=x(s)$.
\end{itemize}
Reference \cite{Apolo:2020qjm} also states that if $x(0)\in D[\mathcal{A}]$, then $x(i/2)\in D[\mathcal{A}^c]$. We show that this condition does not hold for every point inside the diamond in the  Minkowski coordinate patch and that the listed requirements do not fix the relative sign between the left and right moving parts of the vector field. To fix this ambiguity, one needs to impose an additional constraint.

We now show that the flipped boundary modular flow $\zeta'$ satisfies the same four requirements
as the ordinary modular flow $\zeta$. For simplicity, we consider a CFT$_2$ defined on the plane with null coordinates $(U,V)$. We choose the spacelike interval $\mathcal A$ to be symmetric around the origin,
\be
\mathcal{A}: \left(-\frac{l_{\mt{U}}}{2},-\frac{l_{\mt{V}}}{2}\right)\to \left(\frac{l_{\mt{U}}}{2},\frac{l_{\mt{V}}}{2}\right)\,.
\ee
The ordinary modular flow associated with $\mathcal{A}$ is given by
\be
\frac{\zeta}{2\pi}=\left(\frac{U^2}{l_{\mt{U}}}-\frac{l_{\mt{U}}}{4}\right)\p_{\mt{U}}-\left(\frac{V^2}{l_{\mt{V}}}-\frac{l_{\mt{V}}}{4}\right)\p_{\mt{V}}\,.
\ee
The flipped modular flow $\zeta'$ is obtained by reversing the relative sign between the left and right moving sectors
\be
\frac{\zeta'}{2\pi}=\left(\frac{U^2}{l_{\mt{U}}}-\frac{l_{\mt{U}}}{4}\right)\p_{\mt{U}}+\left(\frac{V^2}{l_{\mt{V}}}-\frac{l_{\mt{V}}}{4}\right)\p_{\mt{V}}
\ee
with $l_{\mt{U}},l_{\mt{V}}>0$.
Solving the flow equation $\frac{dx^a(s)}{ds}=\zeta'^a$ yields the integral curve of $\zeta'$
\be
U(s)=\frac{l_{\mt{U}}(2U_0\coth\pi s-l_{\mt{U}})}{2l_{\mt{U}}\coth\pi s-4U_0}\,,\quad V(s)=\frac{l_{\mt{V}}(2V_0\coth\pi s-l_{\mt{V}})}{2l_{\mt{V}}\coth\pi s-4V_0}\,,
\ee
where the integration constants are chosen such that $U(0)=U_0,V(0)=V_0$. As a side remark, the flow generated by $\zeta$ can be obtained by setting $s\to-s$ in $V(s)$ above. 
$\zeta'$ is clearly a linear combination of $\mathfrak{sl}(2,\mathbb{R})$ generators. The flow preserves $\p D[\mathcal A]$ as a set, but fixes only the four corners of the diamond. To see this, we can simply let $U_0=\pm l_{\mt{U}}/2,V_0=\pm l_{\mt{V}}/2$ and find $U(s)=\pm l_{\mt{U}}/2,V(s)=\pm l_{\mt{V}}/2$. For real modular parameter $s$, it can be checked that $U(s)^2<l_{\mt{U}}^2/4,V(s)^2<l_{\mt{V}}^2/4$ provided $(U_0,V_0)$ is inside $D[\mathcal{A}]$. Therefore, the causal diamond is left invariant. The periodicity under $s+i$ should be clear. 

Finally, when $s=\frac{i}{2}$, both modular flows generated map a point inside the causal diamond to the same point
\be
U\left(\frac{i}{2}\right)=\frac{l_{\mt{U}}^2}{4U_0}\,,\quad V\left(\frac{i}{2}\right)=\frac{l_{\mt{V}}^2}{4V_0}\,.
1\ee
As a result, for $U_0V_0 <0$, the image is
not in $D[\mathcal{A}^c]$, but to the future/past of the initial point.

\section{Primary fields and states in the flipped representation}
\label{app:flipped-correlator}

Let $O$ be a primary field. Its conformal weights $(h,\bar h)$ are
defined by its transformation under $z\mapsto f(z)$ and
$\bar z\mapsto\bar f(\bar z)$:
\be
O'(z,\bar z)
 = f'(z)^h\,\bar f'(\bar z)^{\bar h}\,
   O\bigl(f(z),\bar f(\bar z)\bigr).
\label{eq:prim-law}
\ee
The corresponding infinitesimal transformations are generated by
\be\ba
[L_n,O]
 &= \left(z^{n+1}\partial_z+(n+1)h\,z^n\right)O,\\
[\bar L_n,O]
 &= \left(\bar z^{n+1}\partial_{\bar z}
          +(n+1)\bar h\,\bar z^n\right)O.
\ea\ee

Consider now the right-moving automorphism
${\bar L}'_n=-\bar L_{-n}$. The coordinate
${\bar z}'=1/\bar z$ is adapted to the flipped generators, since the transformations they generate take the standard form in $\bar{z}^\prime$
\be
-\bar z^{1-n}\p_{\bar z}=(\bar z')^{1+n}\p_{\bar z'}\,.
\ee
The component of the same field in $\bar{z}^\prime$ is
\be
 O'(z,{\bar z}')
 = \left(\frac{d\bar z}{d{\bar z}'}\right)^{\bar h}
   O\bigl(z,1/{\bar z'}\bigr)
 \propto \bar z^{2\bar h} O(z,\bar z),
\ee
where the proportionality factor is a constant phase.
Including this Jacobian in the transformation law gives
\be
[{\bar L}'_n, O']
 = \left(({\bar z'})^{n+1}\partial_{{\bar z'}}
        +(n+1)\bar h\, ({\bar z'})^{n}\right)  O' .
\ee
Thus the right-moving transformation weight of the field remains
$\bar h$.

Define the flipped vacuum to satisfy
\be
L_n|0\rangle_{\mt{F}}={\bar L'}_n|0\rangle_{\mt{F}}=0,
\qquad n\geq-1.
\ee
We take ${\bar z'}=0$ as the right-moving origin and
assume the usual state--operator correspondence in
$(z,{\bar z'})$. Thus
$ O'(z,{\bar z'})|0\rangle_{\mt{F}}$ is regular at $(0,0)$,
and its constant term defines the state
\be
|O\rangle_{\mt{F}}
 = \lim_{z,{\bar z'}\to0}
   O'(z,{\bar z'})|0\rangle_{\mt{F}} .
\ee
Returning to the original Virasoro generators, we find
\be\ba
L_n|O\rangle_{\mt{F}} &= \bar L_{-n}|O\rangle_{\mt{F}}=0\,,
   \quad n>0\,,\\
L_0|O\rangle_{\mt{F}} &= h|O\rangle_{\mt F}\,,\quad
\bar L_0|O\rangle_{\mt{F}}=-\bar h|O\rangle_{\mt{F}} \,.
\ea\ee
The state is highest weight in the left-moving sector and lowest
weight in the original right-moving sector. Its right-moving
zero-mode eigenvalue is $\bar h'=-\bar h$, where $\bar h$ is the
transformation weight of the field defined in \eqref{eq:prim-law}.

\bibliographystyle{jhep}

\bibliography{main}

\end{document}